\documentclass[11pt,a4paper]{article}

\usepackage[utf8]{inputenc}
\usepackage[T1]{fontenc}
\usepackage[margin=2.6cm]{geometry}
\usepackage{amsmath}
\usepackage{amssymb}
\usepackage{amsthm}
\usepackage{stmaryrd}
\usepackage{booktabs}
\usepackage{graphicx}
\usepackage{tikz}
\usetikzlibrary{arrows.meta}
\usepackage{listings}
\usepackage{url}
\usepackage{microtype}
\usepackage[colorlinks,linkcolor=black,citecolor=black,urlcolor=blue]{hyperref}

\theoremstyle{plain}
\newtheorem{theorem}{Theorem}[section]
\newtheorem{lemma}[theorem]{Lemma}
\newtheorem{corollary}[theorem]{Corollary}
\newtheorem{proposition}[theorem]{Proposition}
\theoremstyle{definition}
\newtheorem{definition}[theorem]{Definition}
\newtheorem{example}[theorem]{Example}
\theoremstyle{remark}
\newtheorem{remark}[theorem]{Remark}

\DeclareUnicodeCharacter{03C6}{\ensuremath{\varphi}}
\DeclareUnicodeCharacter{03C8}{\ensuremath{\psi}}
\DeclareUnicodeCharacter{03B3}{\ensuremath{\gamma}}
\DeclareUnicodeCharacter{03C7}{\ensuremath{\chi}}
\DeclareUnicodeCharacter{0393}{\ensuremath{\Gamma}}
\DeclareUnicodeCharacter{03BB}{\ensuremath{\lambda}}
\DeclareUnicodeCharacter{2115}{\ensuremath{\mathbb{N}}}
\DeclareUnicodeCharacter{22A2}{\ensuremath{\vdash}}
\DeclareUnicodeCharacter{22A8}{\ensuremath{\models}}
\DeclareUnicodeCharacter{27F6}{\ensuremath{\longrightarrow}}
\DeclareUnicodeCharacter{27F9}{\ensuremath{\Longrightarrow}}
\DeclareUnicodeCharacter{27F7}{\ensuremath{\longleftrightarrow}}
\DeclareUnicodeCharacter{2192}{\ensuremath{\to}}
\DeclareUnicodeCharacter{2194}{\ensuremath{\leftrightarrow}}
\DeclareUnicodeCharacter{2200}{\ensuremath{\forall}}
\DeclareUnicodeCharacter{2203}{\ensuremath{\exists}}
\DeclareUnicodeCharacter{00AC}{\ensuremath{\neg}}
\DeclareUnicodeCharacter{2227}{\ensuremath{\wedge}}
\DeclareUnicodeCharacter{2228}{\ensuremath{\vee}}
\DeclareUnicodeCharacter{25A1}{\ensuremath{\Box}}
\DeclareUnicodeCharacter{25C7}{\ensuremath{\Diamond}}
\DeclareUnicodeCharacter{2283}{\ensuremath{\supset}}
\DeclareUnicodeCharacter{2208}{\ensuremath{\in}}
\DeclareUnicodeCharacter{2209}{\ensuremath{\notin}}
\DeclareUnicodeCharacter{2286}{\ensuremath{\subseteq}}
\DeclareUnicodeCharacter{222A}{\ensuremath{\cup}}
\DeclareUnicodeCharacter{2205}{\ensuremath{\emptyset}}
\DeclareUnicodeCharacter{27E8}{\ensuremath{\langle}}
\DeclareUnicodeCharacter{27E9}{\ensuremath{\rangle}}
\DeclareUnicodeCharacter{2261}{\ensuremath{\equiv}}
\DeclareUnicodeCharacter{2260}{\ensuremath{\neq}}
\DeclareUnicodeCharacter{21D2}{\ensuremath{\Rightarrow}}
\DeclareUnicodeCharacter{22C0}{\ensuremath{\bigwedge}}
\DeclareUnicodeCharacter{1D48}{\ensuremath{^{d}}}
\DeclareUnicodeCharacter{1D56}{\ensuremath{^{p}}}

\newcommand{\logikey}{\textsc{LogiKEy}}
\newcommand{\Isa}{Isabelle/HOL}
\newcommand{\Lean}{Lean~4}
\newcommand{\BBK}{BBK}
\newcommand{\lgc}[1]{\textup{\textbf{#1}}}
\newcommand{\K}{\lgc{K}}
\newcommand{\KT}{\lgc{KT}}
\newcommand{\KB}{\lgc{KB}}
\newcommand{\Kfour}{\lgc{K4}}
\newcommand{\KTB}{\lgc{KTB}}
\newcommand{\KBfour}{\lgc{KB4}}
\newcommand{\Sfour}{\lgc{S4}}
\newcommand{\Sfive}{\lgc{S5}}
\newcommand{\KTBfour}{\lgc{KTB4}}
\newcommand{\KD}{\lgc{KD}}
\newcommand{\Kfive}{\lgc{K5}}
\newcommand{\Kfourfive}{\lgc{K45}}
\newcommand{\KDfour}{\lgc{KD4}}
\newcommand{\KDfive}{\lgc{KD5}}
\newcommand{\KDfourfive}{\lgc{KD45}}
\newcommand{\KDB}{\lgc{KDB}}
\newcommand{\KBfive}{\lgc{KB5}}
\newcommand{\GL}{\lgc{GL}}
\newcommand{\der}[2]{#1 \vdash_{#2}}
\newcommand{\thm}[1]{\vdash_{#1}}
\newcommand{\lder}[1]{\vdash^{\mathrm{loc}}_{#1}}
\newcommand{\Dd}{\models^{d}}
\newcommand{\ACC}{\mathcal{C}}
\newcommand{\At}{\mathcal{A}}
\newcommand{\Wd}{\mathcal{W}}
\newcommand{\Fc}{\mathsf{C}}
\newcommand{\Lg}[1]{\mathsf{L}(#1)}
\newcommand{\maxt}[1]{\llparenthesis #1\rrparenthesis}
\newcommand{\mint}[1]{\llbracket #1\rrbracket}
\newcommand{\cl}{\text{ closes}}

\title{Sound and Complete Calculi\\ for Deep and Shallow Embeddings of Modal Logics in HOL}

\author{%
  Christoph Benzm\"uller\thanks{\raggedright University of Bamberg, Germany, and Freie
  Universit\"at Berlin, Germany. \texttt{christoph.benzmueller@uni-bamberg.de},
  \url{https://orcid.org/0000-0002-3392-3093}}
  \and
  Luca Pasetto\thanks{\raggedright University of Luxembourg, Esch-sur-Alzette, Luxembourg.\newline
  \texttt{luca.pasetto@uni.lu},
  \url{https://orcid.org/0000-0003-1036-1718}.\newline The work of Luca Pasetto was supported by
  the Luxembourg National Research Fund (FNR) through the project Logical methods for
  Deontic Explanations (INTER/DFG/23/17415164/LODEX).}}
\date{}

\newcommand{\IsaCodeLines}{8003}

\newcommand{\LeanCodeLines}{9540}
\newcommand{\NumInterp}{22}
\newcommand{\BridgeLines}{64}
\newcommand{\ZornLines}{129}

\begin{document}
\maketitle

\begin{abstract}
Shallow embeddings of modal logics in classical higher-order logic (HOL) make the automation of proof assistants available for these logics. However, they have no object-level syntax and hence no proof calculi. We obtain such calculi from a deep embedding. Benzm\"uller (CADE 2025) related a deep embedding of propositional modal logic to two shallow embeddings by faithfulness theorems. In the maximal shallow embedding, a formula takes the set of worlds, the accessibility relation and the valuation as arguments. In the minimal one, as in earlier shallow embeddings, a formula is a predicate on worlds. On the deep embedding we define Hilbert calculi, parametric in the axiom schemata. These calculi are sound, and one model existence theorem for abstract consistency classes shows that they are strongly complete for the fifteen logics of the modal cube and five further logics. The same theorem proves cut-free tableau calculi for K, KT, K4 and S4 complete. With faithfulness, soundness and completeness give the main result: a formula is derivable in the calculus of a logic if and only if its translation into either shallow embedding is valid on the frames of that logic (in \Isa{} at one type of worlds). The development also covers G\"odel--L\"ob logic, the finite model property, bisimulation, compactness, a multimodal language and public announcement logic (PAL). For PAL, predicates on worlds admit no compositional announcement operator, whereas the formulas of the maximal shallow embedding admit one. The results are formalised twice, in \Isa{} and in \Lean{} without Mathlib, with corresponding main theorems. The statements differ where the logics of the two proof assistants differ. The systems differ most in automation: in \Isa{} a hammer shortens the proofs, and a model finder finds and enumerates countermodels.
\end{abstract}


\smallskip
\noindent\textbf{Source code.}\\
\url{http://logikey.org/tree/master/CoursesAndTutorials/2026-Calculi-DeepShallow};\\
in the arXiv version also as
ancillary files. The formalisations are checked with Isabelle2025-2, Isabelle2026 and
Lean~4 release 4.35.0.

\section{Introduction}
\label{sec:intro}

A \emph{shallow} embedding of an object logic in classical higher-order logic
(HOL)~\cite{church1940} defines the connectives of the object logic as HOL terms. A formula
of the object logic is then a HOL term, and the automation of a HOL prover applies to it
directly. The shallow embeddings of non-classical logics on which this paper builds grew out
of the automation of multimodal and quantified multimodal logics in simple type
theory~\cite{B9,J23} (see~\cite{J41} for an overview), and they were the initial focus of
the \logikey{} methodology~\cite{J48,BenzmuellerKirchnerPasetto26}. A shallow embedding has
no object-level syntax. A \emph{deep} embedding
represents the formulas as a datatype and truth as a recursive function on that datatype.
It supports induction on formulas and hence reasoning about the object logic~\cite{BoultonGGHHT92,GibbonsW14}. The two kinds of embedding thus serve different purposes: the
shallow one serves automation, the deep one metatheory.

Benzm\"uller~\cite{CADE2025,C102afp} formalised one deep and two shallow embeddings of
propositional modal logic (PML) in \Isa{}~\cite{Isabelle}. A model there has, besides an
accessibility relation and a valuation, a set of \emph{admitted} worlds, its
\emph{universe}; the universe is \emph{full} if every world is admitted. In the
\emph{maximal} shallow embedding, a formula takes the
set of admitted worlds, the accessibility relation and the valuation as arguments. In the
\emph{minimal} one, as in earlier \logikey{} work, a formula is a predicate on worlds, and
the relation and the valuation are fixed. The embeddings are
proved \emph{faithful}
to one another: a formula of the deep embedding and its translations into the shallow
embeddings have the same truth value at every admitted world of every model, for the
minimal shallow embedding in models with the full universe (Theorem~\ref{thm:faithful}).
This work extended the focus of \logikey{} from
shallow embeddings to deep and shallow embeddings related by faithfulness. Its journal
version adds deep and shallow embeddings of quantified Boolean formulas~\cite{BenzmuellerKirchner26JAIR}. The approach has since been carried over to first-order
modal logic~\cite{FOMLinHOL} and to monadic second-order logic~\cite{MSOinHOL}.

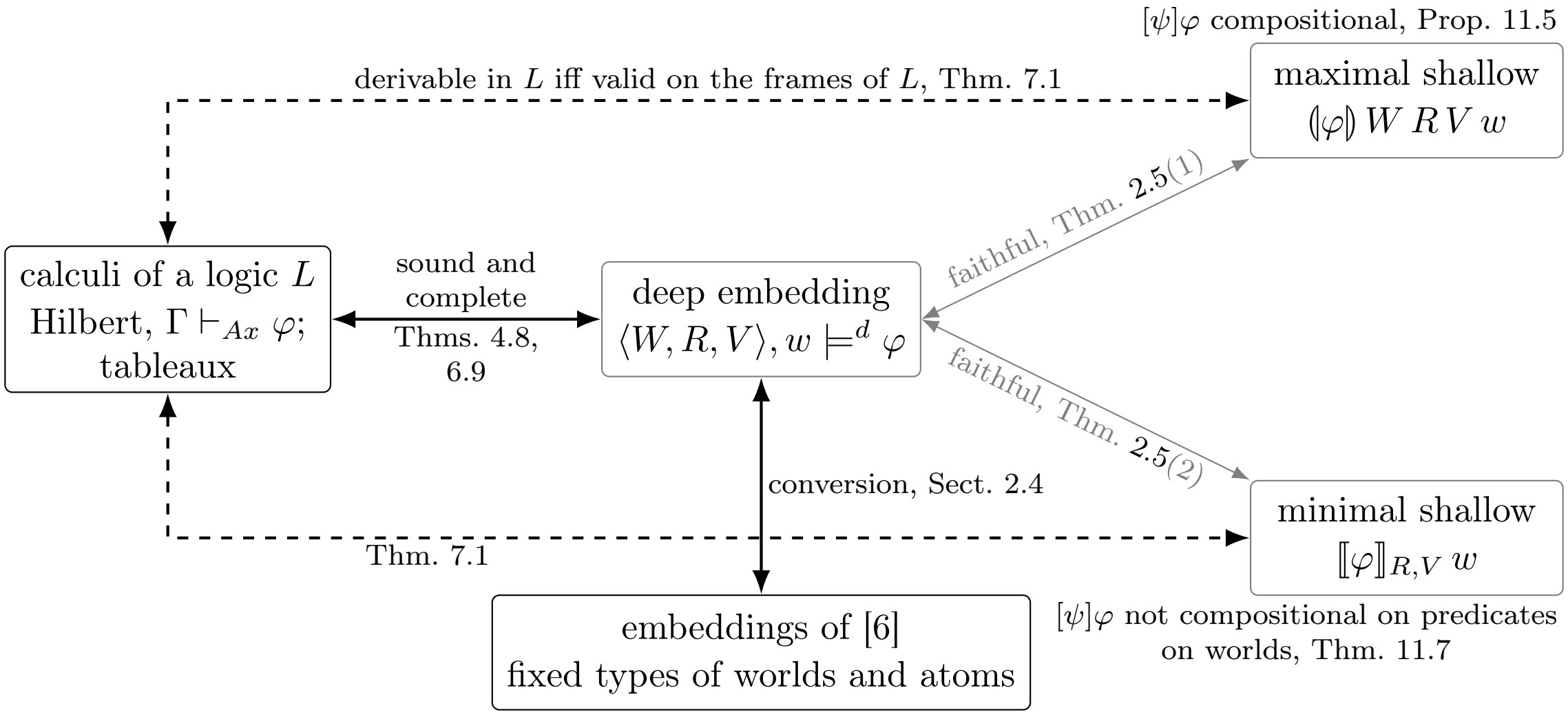
\begin{figure}[t]
\centering
\begin{tikzpicture}[x=1cm,y=1cm,
  box/.style={draw,rounded corners=2pt,align=center,font=\small,inner sep=4pt,
    minimum height=11mm,minimum width=30mm},
  old/.style={{Latex}-{Latex},gray},
  new/.style={{Latex}-{Latex},thick},
  comp/.style={{Latex}-{Latex},thick,dashed},
  lab/.style={font=\scriptsize,align=center,inner sep=1.5pt}]
\node[box] (calc) at (0,0) {calculi of a logic $L$\\[1pt] Hilbert, $\Gamma\vdash_{Ax}\varphi$;\\ tableaux};
\node[box,draw=gray] (deep) at (5.7,0) {deep embedding\\[1pt] $\langle W,R,V\rangle,w\models^{d}\varphi$};
\node[box,draw=gray] (max) at (11.9,2.1) {maximal shallow\\[1pt] $\maxt{\varphi}\,W\,R\,V\,w$};
\node[box,draw=gray] (min) at (11.9,-2.1) {minimal shallow\\[1pt] $\mint{\varphi}_{R,V}\,w$};
\node[box] (entry) at (5.7,-3.2) {embeddings of~\cite{C102afp}\\[1pt] fixed types of worlds and atoms};
\draw[new] (calc) -- node[lab,above]{sound and\\ complete} node[lab,below]{Thms.~\ref{thm:soundness},\\ \ref{thm:strong}} (deep);
\draw[old] (deep.east) -- node[lab,above,sloped,pos=0.5]{faithful, Thm.~\ref{thm:faithful}(1)} (max.south west);
\draw[old] (deep.east) -- node[lab,below,sloped,pos=0.5]{faithful, Thm.~\ref{thm:faithful}(2)} (min.north west);
\draw[comp] (calc.north) |- node[lab,above,pos=0.75]{derivable in $L$ iff valid on the frames of $L$, Thm.~\ref{thm:shallow}} (max.west);
\draw[comp] (calc.south) |- node[lab,below,pos=0.62]{Thm.~\ref{thm:shallow}} (min.west);
\draw[new] (entry) -- node[lab,right]{conversion, Sect.~\ref{sec:poly}} (deep);
\node[lab,anchor=south east] at (max.north east) {$[\psi]\varphi$ compositional, Prop.~\ref{prop:annmax}};
\node[lab,anchor=north east] at (min.south east) {$[\psi]\varphi$ not compositional on predicates\\ on worlds, Thm.~\ref{thm:noann}};
\end{tikzpicture}
\caption{The architecture. Boxes are the calculi and the embeddings, arrows are
equivalences, labelled by the theorems that prove them. Grey: the embeddings and their
faithfulness from~\cite{CADE2025}, here restated with the types of worlds and of atoms as
parameters; black: added in this paper; dashed: obtained by composition. The minimal
shallow embedding has no universe and agrees with the deep one on the full universe.
Announcements $[\psi]\varphi$ (Sect.~\ref{sec:pal}) restrict the universe; predicates on
worlds admit no compositional interpretation of them.}
\label{fig:architecture}
\end{figure}

Neither the formalisation of~\cite{CADE2025,C102afp} nor its journal version defines a
derivability relation. The axioms and rules of the modal systems occur in them only as
formulas and inferences that are proved valid. Soundness and completeness of a calculus
therefore cannot be stated for them.
Fig.~\ref{fig:architecture} shows the three embeddings and what this paper adds to them.

\paragraph*{Research questions.} This paper adds proof theory to the three embeddings:
calculi, with theorems of soundness and completeness. It addresses the following
questions.
\begin{description}
\item[RQ1 (Calculi).] Can the deep embedding be equipped with proof calculi whose soundness
  and completeness are established by one argument for a family of normal modal logics,
  and not logic by logic?
\item[RQ2 (Transfer).] The shallow embeddings have no syntax on which derivability could be
  defined. Do soundness and completeness of such a calculus carry over to them, and in what
  form?
\item[RQ3 (Scope).] How far does the completeness argument reach? Does it cover calculi
  other than Hilbert calculi, logics for which the canonical model argument fails, and
  extensions of the language?
\item[RQ4 (Universe).] The deep and the maximal shallow embedding have an explicit universe
  of worlds, which the minimal shallow embedding lacks. Where does the universe affect the
  metatheory, and what does a minimal shallow embedding need when the language is extended?
\item[RQ5 (Host system).] Which statements of such a development depend on the logic of the
  proof assistant in which it is carried out?
\end{description}

\paragraph*{Contributions.} The three primary contributions answer RQ1, RQ2 and RQ4.
\begin{enumerate}
\item \emph{Parametric calculi with one completeness argument (RQ1).} The Hilbert calculi
  on the deep embedding are parametric in a set of axioms and in a set of hypotheses
  (Sect.~\ref{sec:calculi}). One model existence theorem for abstract consistency
  classes~\cite{Smullyan1968,Fitting1983,Andrews71,BKK2004} is parametric in the axioms and is
  proved for classes that need not be saturated (Sect.~\ref{sec:acc}). The calculi are
  sound, and the instantiated theorem yields strong completeness for the fifteen logics of
  the modal cube and for \textbf{S4.2}, \textbf{S4.3}, \textbf{KD!}, \textbf{KDe} and
  \textbf{Triv} (Sects.~\ref{sec:soundness}, \ref{sec:completeness} and~\ref{sec:logics});
  over a type of atoms with one element, the inclusion order of the cube is determined
  (Theorem~\ref{thm:order}). Applied a second time, to
  cut-free tableau calculi for \K, \KT, \Kfour{} and \Sfour{} as an example, the same theorem
  proves them complete, and with it the admissibility of cut (Sect.~\ref{sec:tableau}).
\item \emph{Transfer to the shallow embeddings (RQ2).} A formula is derivable in the
  calculus of a logic if and only if its translation is valid, in either shallow embedding,
  on the frames of that logic (Theorem~\ref{thm:shallow}, the dashed arrows of
  Fig.~\ref{fig:architecture}). In \Lean{} this is one equivalence, in which validity
  quantifies over the types of worlds; in \Isa, where a statement cannot quantify over types,
  it is soundness at every type of worlds together with the equivalence at one type of
  worlds, the \emph{canonical type} (Remark~\ref{rem:worldtype}). The calculi are thus sound and complete proof systems
  for the shallow embeddings, where the automation of HOL applies. The theorem cannot be
  obtained for the embeddings of~\cite{CADE2025,C102afp} as they stand: at their fixed type
  of worlds completeness is not provable, and for the minimal shallow embedding, which fixes
  the accessibility relation as a constant, the theorem cannot be stated. We restate the three embeddings with the types
  of worlds and of atoms as parameters and derive the published faithfulness theorems from
  the restated ones (Sect.~\ref{sec:poly}).
\item \emph{The universe (RQ4).} The deep and the maximal shallow embedding evaluate a
  formula relative to a set of admitted worlds, the universe; the minimal shallow embedding
  has none. The universe matters in three places.
  \begin{itemize}
  \item \emph{Frame conditions.} A condition with an existential quantifier, such as
    seriality (every world has a successor), must require the witness to be admitted
    (Sect.~\ref{sec:serial}). On the full universe, and hence for the minimal shallow
    embedding, seriality in its usual form, $\forall x\,\exists y.\ R\,x\,y$, suffices.
  \item \emph{Operators that change the model.} A public announcement restricts the
    universe. The announcement operator has a \emph{compositional} interpretation, one in
    which the translation of an announcement formula is a function of the translations of
    its parts, in the maximal
    shallow embedding (Proposition~\ref{prop:annmax}) and none on predicates on worlds
    (Theorem~\ref{thm:noann}). What is minimal thus depends on the language: a
    compositional shallow embedding of public announcement logic needs formulas that depend
    on more than a world. Formulas that take the universe as an argument suffice, and so do
    formulas that take the relation (Remark~\ref{rem:noann}). We carry out the argument for
    announcements and expect it to carry over to other operators that change a component of
    the model which the minimal shallow embedding keeps fixed, for instance the action
    models of dynamic epistemic logic~\cite{10.5555/645876.671885} or factual
    change~\cite{benthem2006}.
  \item \emph{Bisimulation.} Invariance under bisimulation holds for the translations of the
    formulas of the deep embedding, but not for all formulas of a shallow embedding
    (Remark~\ref{rem:shallowinv}).
  \end{itemize}
\end{enumerate}

\paragraph*{Scope (RQ3).} The model existence theorem does not refer to a calculus. It
therefore serves both the Hilbert and the tableau calculi of contribution~1. For the G\"odel--L\"ob logic \GL{}
the canonical model argument fails; its completeness and finite model property are proved with a finite
model built from the same maximal consistent sets. The development further proves the
finite model property of the logics of the cube by filtration, closure under uniform
substitution, bisimulation invariance, the Hennessy--Milner theorem and compactness
(Sect.~\ref{sec:meta}). It extends to a multimodal language and to public announcement
logic (Sect.~\ref{sec:dynamic}).

\paragraph*{Two formalisations (RQ5).} The results are formalised in \Isa{} and in
\Lean{}~\cite{Lean4}, the latter using only Lean's core library and not Mathlib~\cite{mathlib}. The results exist in both formalisations, with these exceptions: the theory that relates our embeddings
to the published formalisation (Sect.~\ref{sec:poly}), the search for countermodels with
\texttt{nitpick} and a corollary that uses a type class (\texttt{K\_iff\_infinite}) exist
in \Isa{} alone; the port of the test theories of the published formalisation and the
observation that the Hennessy--Milner theorem needs an atom exist in \Lean{} alone. The two formalisations have the same structure and, up to a suffix
in \Isa, the same names for the main theorems. The correspondence of their
declarations, including the auxiliary lemmas that have no counterpart, is generated from
the sources. The statements differ where the logics of the two systems differ: HOL has no
quantification over types inside a statement, no empty types and no dependent types. All
other differences are choices of encoding (Sect.~\ref{sec:parallel}). The \Lean{} core has premise selection
for its own automation, but no hammer that calls external provers and no model finder. In
\Isa{} the hammer shortens the proofs, and the model finder finds and enumerates the
countermodels that \Lean{} has to be given.

\paragraph*{What is new.} We distinguish known results that are formalised here, new
results, and what is new as a formalisation.
\begin{itemize}
\item \emph{Known results, formalised here.} Completeness of the logics of the cube and of
  \GL, the finite model property, the Hennessy--Milner theorem and compactness are textbook
  results~\cite{BlackburnDeRijkeVenema2001}. Model existence for abstract consistency
  classes that need not be saturated, with cut-free completeness as its application, is
  classical~\cite{Smullyan1968,Fitting1983}. Several of these results have been formalised
  before, notably in the HOLMS library in HOL Light~\cite{BilottaMaggesiPeriniBrogi26} and
  in the modal logic library that originated in the Foundation project, in \Lean{} with
  Mathlib~\cite{Foundation,SaitouNoguchi26} (Sect.~\ref{sec:related}). Completeness proofs
  that are generic in the calculus exist as well~\cite{Synthetic_Completeness-AFP}.
\item \emph{New results.} The transfer of soundness and completeness to shallow embeddings
  (contribution~2), and the observation, formalised here, that the announcement operator,
  an operator that changes the model, has no compositional interpretation on predicates on
  worlds (contribution~3). The latter is related to the failure of uniform substitution in
  public announcement logic~\cite{holliday2013}.
\item \emph{New as a formalisation.} One body of results, parametric in the axioms, that
  covers twenty logics, \GL{} and two kinds of calculi and is formalised in two proof
  assistants. The two formalisations are aligned in their structure and in the names of
  their theorems; this makes each result checkable in both systems and the two systems
  directly comparable (Sect.~\ref{sec:parallel}).
\end{itemize}

\paragraph*{Outline.} Sect.~\ref{sec:preliminaries} recalls PML, the three embeddings and
the faithfulness theorems. Sects.~\ref{sec:calculi} to~\ref{sec:completeness} define the
Hilbert calculi and prove soundness, model existence and completeness.
Sect.~\ref{sec:shallow} transfers these results to the shallow embeddings, and
Sect.~\ref{sec:logics} applies them to the twenty logics. Sect.~\ref{sec:tableau} treats
the tableau calculi, Sect.~\ref{sec:meta} further metatheory, and Sect.~\ref{sec:dynamic}
the two extensions of the language. Sect.~\ref{sec:parallel} compares the two
formalisations. Sect.~\ref{sec:related} discusses related work, and
Sect.~\ref{sec:conclusion} returns to the research questions.

\section{Preliminaries}
\label{sec:preliminaries}

This section introduces the two proof assistants (Sect.~\ref{sec:hosts}) and propositional
modal logic (Sect.~\ref{sec:pml}), recalls the three embeddings of~\cite{CADE2025} and their
faithfulness (Sect.~\ref{sec:embeddings}), and explains why and how we restate them
(Sect.~\ref{sec:poly}).

\subsection{HOL and the two proof assistants}
\label{sec:hosts}

Classical higher-order logic (HOL) is Church's simple theory of types~\cite{church1940}:
terms are simply typed $\lambda$-terms, and formulas are terms of the type of truth
values. We write $\alpha\Rightarrow\beta$ for the type of functions from $\alpha$ to
$\beta$; a set of elements of type $\alpha$ is represented by a predicate, a term of type
$\alpha\Rightarrow\mathtt{bool}$. Accordingly we write $W\,x$ for $x\in W$ and $R\,x\,y$
for $(x,y)\in R$.

\Isa{}~\cite{Isabelle} implements HOL with type variables that are implicitly universally
quantified at the outermost level of a statement. Every type is non-empty. Its automation
includes \texttt{simp}, \texttt{auto}, \texttt{blast}, \texttt{metis}, the \emph{hammer}
\texttt{sledgehammer}~\cite{blanchette2016hammering,sledgehammerSMT}, which passes a goal
to external provers and reconstructs the proof they return, and the model finder
\texttt{nitpick}~\cite{nitpick}, which searches for countermodels. \Lean{}~\cite{Lean4}
implements a dependent type theory with a constructive core and classical axioms that a
proof may use. Its types are stratified into levels, which Lean calls universes; a
statement can quantify over the types of one level, and a type may be empty. In this paper
the word \emph{universe} denotes the set of admitted worlds of a model
(Definition~\ref{def:truth}), and the levels of \Lean{} are called \emph{universe levels}.

Both formalisations use the same basic vocabulary of their systems: truth values, natural
numbers, lists, the option type and classical choice. The \Isa{}
formalisation takes it from the theory \texttt{Main} of HOL, and the \Lean{} formalisation from
Lean's core library. For \GL, the \Lean{} formalisation also uses the well-foundedness of the
core library, whereas the \Isa{} formalisation states the corresponding induction principle
directly (Definition~\ref{def:gl}). The \Lean{} formalisation depends on no other library; in particular it
does not use Mathlib~\cite{mathlib}, the main library of \Lean.

\paragraph*{Names of formal statements.} The name of the formal statement is given in
typewriter font, in the heading of a statement or in the text.
Where the two formalisations use different names, both are given, separated by a
slash, the \Isa{} name first: the heading of Definition~\ref{def:deriv} reads
\texttt{DerivP}\,/\,\texttt{Deriv}. Names separated by commas belong to different
statements. Only the \Lean{} name is given where the \Isa{} name differs from it just by a
suffix (\texttt{P} for the development of Sect.~\ref{sec:poly}, \texttt{N}
for the multimodal language and \texttt{AP} for the language with announcements,
Sect.~\ref{sec:dynamic}) or in spelling: \Isa{} writes an underscore for the dot of a
\Lean{} name and \texttt{0} for the subscript, as in \texttt{Closed\_mono} for
\texttt{Closed.mono} and \texttt{tab\_acc0} for \texttt{tab\_acc}$_0$. The namespace of a
\Lean{} name is omitted where the remaining name is the \Isa{} name, as in
\texttt{weaken\_axioms} for \texttt{Deriv.weaken\_axioms}.

\subsection{Propositional modal logic}
\label{sec:pml}

\begin{definition}[Formulas; {\cite[Sect.~2]{CADE2025}}, cf.\
  {\cite[Def.~1.9]{BlackburnDeRijkeVenema2001}}]
\label{def:fm}
Let $\At$ be a set of \emph{atoms}. The \emph{formulas} over $\At$ are given by
\[ \varphi,\psi ::= a \mid \neg\varphi \mid \varphi\supset\psi \mid \Box\varphi
   \qquad (a\in\At). \]
We use the abbreviations $\varphi\vee\psi := \neg\varphi\supset\psi$,
$\varphi\wedge\psi := \neg(\varphi\supset\neg\psi)$,
$\Diamond\varphi := \neg\Box\neg\varphi$, and, for an atom $a$, $\top_a := a\supset a$ and
$\bot_a := \neg\top_a$.
\end{definition}

The language has no constant for truth or falsity; $\top_a$ and $\bot_a$ depend on an
atom, and over an empty set of atoms there are no formulas.

\begin{definition}[Models, truth and validity {\cite[Sects.~2 and~4]{CADE2025}}]
\label{def:truth}
Let $\Wd$ be a set of \emph{worlds}. A \emph{model} is a triple $M=\langle W,R,V\rangle$ of
a \emph{universe} $W\subseteq\Wd$, an \emph{accessibility relation}
$R\subseteq\Wd\times\Wd$ and a \emph{valuation} $V$ that assigns to every atom a subset of
$\Wd$. A world is \emph{admitted} in $M$ if it belongs to $W$, and the universe is \emph{full} if
$W=\Wd$. \emph{Truth} of a formula at
a world $w$ is defined by recursion on the formula:
\begin{align*}
M,w\models a &\iff w\in V(a), &
M,w\models\varphi\supset\psi &\iff M,w\not\models\varphi \text{ or } M,w\models\psi,\\
M,w\models\neg\varphi &\iff M,w\not\models\varphi, &
M,w\models\Box\varphi &\iff M,v\models\varphi \text{ for all } v\in W \text{ with } R\,w\,v .
\end{align*}
A formula $\varphi$ is \emph{valid} over $\Wd$ if $M,w\models\varphi$ for every model
$M$ with the set of worlds $\Wd$ and every world $w$ admitted in $M$.
\end{definition}

\begin{remark}[The universe]
\label{rem:universe}
If every world is admitted, that is $W=\Wd$, Definition~\ref{def:truth} is the usual
relational semantics~\cite[Defs.~1.19 and~1.20]{BlackburnDeRijkeVenema2001}. In general, let
$w$ be admitted in $\langle W,R,V\rangle$. Then $\varphi$ is true at $w$ if and only if
$\varphi$ is true at $w$, in the usual sense, in the model whose set of worlds is $W$ and
whose relation and valuation are $R$ and $V$ restricted to $W$
(\texttt{evalP\_restrict}\,/\,\texttt{eval\_restrict},
instances of a lemma that is proved by induction on $\varphi$). The semantics is therefore
the usual one. The universe
is a separate component of a model because in HOL the worlds are the elements of a type,
and a type cannot depend on a term; the domain of a model is varied by a predicate on the
type~\cite{CADE2025}. \Lean{} has types that depend on terms, and \texttt{eval\_restrict}
uses one, the subtype of the admitted worlds; \texttt{evalP\_restrict} assumes instead a
type that is a copy of the universe. The \Lean{} formalisation nevertheless keeps the
universe in the definition of truth, as the formalisation of~\cite{CADE2025,C102afp} does. In Sect.~\ref{sec:pal} an
announcement restricts the universe to the worlds at which the announced formula is true.
\end{remark}

\subsection{The three embeddings and their faithfulness}
\label{sec:embeddings}

\begin{definition}[Embeddings of PML in HOL {\cite[Sects.~4--6]{CADE2025}}]
\label{def:emb}
Let $\mathtt{w}$ be the HOL type of worlds and $\mathcal{S}$ the HOL type of atoms.
\begin{enumerate}
\item The \emph{deep embedding} consists of the datatype \texttt{PML} of formulas
  (Definition~\ref{def:fm}), with constructors $a^{d}$, $\neg^{d}$, $\supset^{d}$ and
  $\Box^{d}$, and of the primitive recursive predicate $\langle W,R,V\rangle,w\Dd\varphi$
  that implements Definition~\ref{def:truth}; the universe $W$ is a predicate on
  $\mathtt{w}$.
\item In the \emph{maximal shallow embedding} a formula is a HOL term that takes a
  universe, a relation, a valuation and a world as arguments. The connectives are
  operations on such terms, for instance
  $\Box^{s}\varphi := \lambda W\,R\,V\,w.\ \forall v.\ W\,v\rightarrow R\,w\,v\rightarrow
  \varphi\,W\,R\,V\,v$.
\item In the \emph{minimal shallow embedding} a relation $R$ and a valuation $V$ are fixed,
  in~\cite{C102afp} as constants, and a formula is a predicate on worlds, for instance
  $\Box^{m}\varphi := \lambda w.\ \forall v.\ R\,w\,v\rightarrow\varphi\,v$.
\end{enumerate}
The \emph{translations} $\maxt{\cdot}$ and $\mint{\cdot}_{R,V}$ map a formula of the deep
embedding to the maximal and to the minimal shallow embedding by replacing each
constructor with the corresponding operation. A formula of the maximal shallow embedding
is \emph{valid} if it holds for all $W$, $R$, $V$ and all worlds admitted by $W$.
\end{definition}

\begin{theorem}[Faithfulness; cf.\ {\cite[Sect.~7]{CADE2025}}; \texttt{deep\_max\_pointwise},
  \texttt{deep\_min\_pointwise}]
\label{thm:faithful}
For every formula $\varphi$ of the deep embedding, all $W$, $R$ and $V$, and every world
$w$:
\begin{enumerate}
\item $\langle W,R,V\rangle,w\Dd\varphi$ if and only if
  $\maxt{\varphi}\,W\,R\,V\,w$;
\item $\langle\Wd,R,V\rangle,w\Dd\varphi$ if and only if $\mint{\varphi}_{R,V}\,w$, where
  $\Wd$ is the full universe.
\end{enumerate}
\end{theorem}

The theorems \texttt{Faithful1a} and \texttt{Faithful2} of~\cite{C102afp} are instances of
the two parts: \texttt{Faithful1a} is part~(1) for the admitted worlds $w$, and
\texttt{Faithful2} is part~(2) for the relation and the valuation that~\cite{C102afp} fixes.
Consequently a formula of the deep embedding is valid if and only if its
maximal shallow translation is valid (\texttt{deepValid\_iff\_maxValid}; \texttt{Faithful1b}
in~\cite{C102afp}), and the two shallow translations of a formula agree on the full
universe (\texttt{max\_min\_pointwise}; \texttt{Faithful3} in~\cite{C102afp}). These are
the four faithfulness theorems of~\cite{C102afp}.

\subsection{The polymorphic reformulation}
\label{sec:poly}

The \Isa{} formalisation of~\cite{CADE2025} is published as an entry of the Archive of
Formal Proofs~\cite{C102afp}. In what follows we call it \emph{the entry}. It declares the type $\mathtt{w}$ of worlds and the type $\mathcal{S}$ of atoms by \texttt{typedecl}, as
unspecified non-empty types, and its minimal shallow embedding fixes $R$ and $V$ as
constants. The results of this paper cannot be obtained in this setting, for three reasons.
\begin{enumerate}
\item \emph{Completeness is not provable at the type $\mathtt{w}$.} Nothing is known about
  $\mathtt{w}$ except that it is non-empty. It may have a single element, and over a
  one-element type the formulas $\Box a\supset\Box\Box a$, $a\supset\Box\Diamond a$ and
  $\Diamond a\supset\Box\Diamond a$ are valid for every atom $a$. They are not derivable in
  the calculus of the basic modal logic \K{} of Sect.~\ref{sec:calculi}
  (\texttt{oneWorld\_valid\_4B5}, stated for a type of atoms with one element), which is
  therefore not complete at $\mathtt{w}$. Our
  completeness proof uses a type of worlds whose elements are sets of formulas
  (Sect.~\ref{sec:acc}).
\item \emph{Validity for all relations with a given property cannot be expressed for the
  minimal shallow embedding.} Its box operator is defined from the constant $R$. A statement
  about this embedding therefore concerns one relation and cannot quantify over the
  relations with a property such as reflexivity, as the transfer of soundness and completeness requires
  (Sect.~\ref{sec:shallow}).
\item \emph{Models and atoms cannot be chosen.} For the reason given in (1), no theorem can
  provide a model with two distinct worlds at the type $\mathtt{w}$, nor two distinct atoms
  at the type $\mathcal{S}$. The non-derivability results are proved with countermodels on
  finite types (Sect.~\ref{sec:soundness}), and the calculus for announcements takes
  formulas as atoms (Sect.~\ref{sec:pal}).
\end{enumerate}

Our \Isa{} session \texttt{FaithfulPMLinHOL\_Calculi} therefore restates the three
embeddings with the type of atoms and the type of worlds as type parameters: the datatype
$\mathtt{'a\ PMLP}$ has the four constructors of \texttt{PML}, the truth predicate is
defined by the same four equations for a universe of type
$\mathtt{'w}\Rightarrow\mathtt{bool}$, and the minimal shallow embedding takes $R$ and $V$
as arguments. The syntax is thus polymorphic in the type of atoms only: the datatype of
formulas takes it as its parameter. The semantics is polymorphic in the type of atoms and in
the type of worlds: universes, relations, valuations and the truth predicate take both. All results of this paper are stated for these polymorphic embeddings, and
the theories that contain them do not import the entry. One further theory, the
\emph{bridge}, relates the two. Its conversions \texttt{toEntry} and \texttt{ofEntry}
between $\mathcal{S}\ \mathtt{PMLP}$ and \texttt{PML} are mutually inverse. At the types
$\mathcal{S}$ and $\mathtt{w}$ they preserve truth (\texttt{evalP\_eq\_RelativeTruthD}),
validity and both translations. The four faithfulness theorems of the entry therefore
follow from their polymorphic versions, and the faithfulness results of~\cite{CADE2025} are
instances of the results used here. The bridge transfers only the semantics: derivability
is defined on $\mathtt{'a\ PMLP}$ only, and a statement about a formula of the entry is
obtained through \texttt{ofEntry}.

The \Lean{} formalisation has both types as parameters from the beginning. It contains a
port of the entry: the three embeddings, the translations, the faithfulness theorems,
and the test suite of the entry, in which the countermodels that \texttt{nitpick} finds in
\Isa{} are stated as theorems of non-validity.

\paragraph*{Conventions.} From now on $\At$ is an arbitrary type of atoms, a formula is an
element of $\mathtt{'a\ PMLP}$ in \Isa{} and of the corresponding inductive type in \Lean,
models are taken over an arbitrary type of worlds, and $M,w\models\varphi$ denotes the
polymorphic truth predicate. Statements are given in mathematical notation.

Listings show \Isa{} text in a simplified notation. The polymorphic constants of \Isa{} carry
a suffix \texttt{P} (\texttt{canonRP}, \texttt{SubsetP}) and their notation a
superscript $p$. The listings drop both, except in the type names $\mathtt{'a\ PMLP}$ and
$\mathtt{'a\ FormulaSetP}$ and in \texttt{DerivP}. They keep the superscript $d$ of the
entry on the constructors, write derivability as $\Gamma\vdash[Ax]\,\varphi$, and write
list membership \texttt{MemL} as $\in$. In both formalisations a set of formulas is a
predicate on formulas and may be infinite. Where a statement needs finitely many formulas
(the hypotheses of a local consequence, a tableau branch, the subformulas of a formula) it
uses a list; a list may contain a formula more than once and is not identified with the
set of its members. We write $[]$ for the empty
list, $\chi\mathbin{\#}L$ for the list $L$ with $\chi$ added at its head, and
$\mathrm{map}\,f\,L$ for the list of the values of $f$ at the members of $L$.

\section{Hilbert calculi}
\label{sec:calculi}

This section defines the Hilbert calculi on the deep embedding (RQ1). A calculus is
parametric in a set of axioms and in a set of hypotheses; the logics of this paper are
obtained by choosing the axioms.

\begin{definition}[Schemata and presentations]
\label{def:presentation}
A \emph{presentation} is a set $Ax$ of formulas; its members are called \emph{axioms}. An
\emph{axiom schema} is a formula with metavariables for formulas, such as
$\Box\varphi\supset\varphi$. We identify a schema with the set of its instances, so that a
schema is a presentation and schemata can be united.
\end{definition}

Every set of formulas is a presentation. The presentations of this paper for the language
of Definition~\ref{def:fm} are unions of the schemata of Table~\ref{tab:schemata} and of
the schemata that Sects.~\ref{sec:extensions} and~\ref{sec:gl} add. The \emph{instance of}
a schema of Table~\ref{tab:schemata} \emph{at} a formula $\chi$ is its instance with
$\varphi=\chi$.

\begin{table}[t]
\centering
\caption{The five schemata of the modal cube. The last two columns give the name of the
set of instances in \Isa{} and in \Lean.}
\label{tab:schemata}
\small
\begin{tabular}{@{}llll@{}}
\toprule
Schema & Instances & \Isa & \Lean \\
\midrule
D & $\Box\varphi\supset\Diamond\varphi$ & \texttt{SchemaD} & \texttt{Schema.D} \\
T & $\Box\varphi\supset\varphi$ & \texttt{SchemaT} & \texttt{Schema.T} \\
B & $\varphi\supset\Box\Diamond\varphi$ & \texttt{SchemaB} & \texttt{Schema.B} \\
4 & $\Box\varphi\supset\Box\Box\varphi$ & \texttt{SchemaFour} & \texttt{Schema.Four} \\
5 & $\Diamond\varphi\supset\Box\Diamond\varphi$ & \texttt{SchemaFive} & \texttt{Schema.Five} \\
\bottomrule
\end{tabular}
\end{table}

\begin{definition}[Derivability; \texttt{DerivP}\,/\,\texttt{Deriv}]
\label{def:deriv}
Let $Ax$ be a presentation and $\Gamma$ a set of formulas, the \emph{hypotheses}. The
relation $\der{\Gamma}{Ax}\varphi$, read ``$\varphi$ is \emph{derivable} from $\Gamma$ in
the calculus of $Ax$'', is defined inductively by the following eight rules.
\begin{description}
\item[\normalfont(Hyp)] Every member of $\Gamma$ is derivable.
\item[\normalfont(Ax)] Every member of $Ax$ is derivable.
\item[\normalfont(H1)] Every instance of $\varphi\supset(\psi\supset\varphi)$ is derivable.
\item[\normalfont(H2)] Every instance of
  $(\varphi\supset(\psi\supset\gamma))\supset((\varphi\supset\psi)\supset(\varphi\supset\gamma))$
  is derivable.
\item[\normalfont(H3)] Every instance of
  $(\neg\varphi\supset\neg\psi)\supset(\psi\supset\varphi)$ is derivable.
\item[\normalfont(K)] Every instance of
  $\Box(\varphi\supset\psi)\supset(\Box\varphi\supset\Box\psi)$ is derivable.
\item[\normalfont(MP)] If $\varphi\supset\psi$ and $\varphi$ are derivable, so is $\psi$
  (\emph{modus ponens}).
\item[\normalfont(Nec)] If $\varphi$ is derivable, so is $\Box\varphi$
  (\emph{necessitation}).
\end{description}
We write $\thm{Ax}\varphi$ for
$\der{\emptyset}{Ax}\varphi$ and call $\varphi$ a \emph{theorem} of $Ax$.
\end{definition}

Fig.~\ref{fig:deriv} shows the definition in \Isa. The \Lean{} definition has the same
eight rules and the same order of parameters.

\begin{figure}[t]
\begin{lstlisting}
type_synonym 'a Schema = "'a PMLP ⇒ bool"
type_synonym 'a Hyps   = "'a PMLP ⇒ bool"

inductive DerivP :: "'a Schema ⇒ 'a Hyps ⇒ 'a PMLP ⇒ bool"
  for Ax :: "'a Schema" and Γ :: "'a Hyps" where
  hyp: "Γ φ ⟹ Γ ⊢[Ax] φ"
| ax:  "Ax φ ⟹ Γ ⊢[Ax] φ"
| h1:  "Γ ⊢[Ax] φ ⊃ᵈ (ψ ⊃ᵈ φ)"
| h2:  "Γ ⊢[Ax] (φ ⊃ᵈ (ψ ⊃ᵈ γ)) ⊃ᵈ ((φ ⊃ᵈ ψ) ⊃ᵈ (φ ⊃ᵈ γ))"
| h3:  "Γ ⊢[Ax] (¬ᵈφ ⊃ᵈ ¬ᵈψ) ⊃ᵈ (ψ ⊃ᵈ φ)"
| k:   "Γ ⊢[Ax] □ᵈ(φ ⊃ᵈ ψ) ⊃ᵈ (□ᵈφ ⊃ᵈ □ᵈψ)"
| mp:  "Γ ⊢[Ax] φ ⊃ᵈ ψ ⟹ Γ ⊢[Ax] φ ⟹ Γ ⊢[Ax] ψ"
| nec: "Γ ⊢[Ax] φ ⟹ Γ ⊢[Ax] □ᵈφ"
\end{lstlisting}
\caption{Derivability in \Isa. Presentations and sets of hypotheses are predicates on
formulas. For readability the listing writes $\Gamma\vdash[Ax]\,\varphi$ for
\texttt{DerivP Ax $\Gamma$ $\varphi$}; in the source this notation is introduced after the
definition.}
\label{fig:deriv}
\end{figure}

\begin{definition}[Logic of a presentation]
\label{def:logic}
The \emph{logic} of a presentation $Ax$ is the set $\Lg{Ax} := \{\varphi \mid
\thm{Ax}\varphi\}$ of its theorems. Two presentations are \emph{equivalent},
$Ax_1\equiv Ax_2$, if $\Lg{Ax_1}=\Lg{Ax_2}$. We write $Ax_1\le Ax_2$ if
$\Lg{Ax_1}\subseteq\Lg{Ax_2}$, and $Ax_1< Ax_2$ if moreover some theorem of $Ax_2$ is not a
theorem of $Ax_1$.
\end{definition}

\begin{definition}[The modal cube; cf.\ {\cite[Sect.~8]{sep-logic-modal}}]
\label{def:cube}
The \emph{modal cube} is the family of the logics of the $32$ unions of the schemata D, T,
B, 4 and 5 of Table~\ref{tab:schemata}. A union is named by \K{} followed by the letters of
its schemata, so that \K{} is the empty presentation and, for instance,
$\KDfourfive=\mathrm{SchemaD}\cup\mathrm{SchemaFour}\cup\mathrm{SchemaFive}$; the unions
of T and 4 and of T and 5 have the customary names \Sfour{} and \Sfive, so that
$\Sfive=\mathrm{SchemaT}\cup\mathrm{SchemaFive}$.
\end{definition}

A name such as \KT{} denotes a presentation; we also use it for the logic of that
presentation where no confusion can arise.

\begin{lemma}[\texttt{DerivP\_mono}\,/\,\texttt{Deriv.mono}; \texttt{weaken\_axioms}]
\label{lem:mono}
Let $Ax$, $Ax'$, $Ax_1$ and $Ax_2$ be presentations and $\Gamma$, $\Gamma'$ sets of
hypotheses.
\begin{enumerate}
\item If $Ax\subseteq Ax'$ and $\Gamma\subseteq\Gamma'$, then $\der{\Gamma}{Ax}\varphi$
  implies $\der{\Gamma'}{Ax'}\varphi$.
\item If every member of $Ax_1$ is a theorem of $Ax_2$, then $Ax_1\le Ax_2$.
\end{enumerate}
\end{lemma}
\begin{proof}
Both parts are proved by induction on derivations.
\end{proof}

\begin{lemma}[\texttt{deriv\_iff\_deriv\_union}]
\label{lem:hypaxioms}
$\der{\Gamma}{Ax}\varphi$ if and only if $\thm{Ax\cup\Gamma}\varphi$.
\end{lemma}
\begin{proof}
Each direction is an induction on derivations.
\end{proof}

Derived rules are proved once, for all $Ax$ and $\Gamma$, and used throughout. From H1--H3
follow the theorems $\varphi\supset\varphi$, $\neg\varphi\supset(\varphi\supset\psi)$,
$\neg\neg\varphi\supset\varphi$, $\varphi\supset\neg\neg\varphi$,
$(\varphi\supset\psi)\supset(\neg\psi\supset\neg\varphi)$ and
$(\varphi\supset\psi)\supset((\varphi\supset\neg\psi)\supset\neg\varphi)$, and the rules
that infer $\varphi\supset\chi$ from $\varphi\supset\psi$ and $\psi\supset\chi$, and
$\psi\supset\varphi$ from $\varphi$ (\texttt{imp\_self}, \texttt{explosion}, \texttt{dne},
\texttt{dni}, \texttt{contrapos}, \texttt{reductio}, \texttt{imp\_trans},
\texttt{imp\_weaken}). From K follows the rule that infers $\Box\psi$ from
$\Box(\varphi\supset\psi)$ and $\Box\varphi$ (\texttt{box\_mp}), and from necessitation
and K the rule that infers $\Box\varphi\supset\Box\psi$ from $\varphi\supset\psi$
(\texttt{box\_mono}).

\begin{example}[\texttt{box\_mono}]
\label{ex:boxmono}
If $\der{\Gamma}{Ax}\varphi\supset\psi$, then $\der{\Gamma}{Ax}\Box\varphi\supset\Box\psi$:
\[
\begin{array}{@{}r@{\quad}l@{\qquad}l@{}}
1. & \varphi\supset\psi & \text{derivable by assumption}\\
2. & \Box(\varphi\supset\psi) & \text{necessitation, 1}\\
3. & \Box(\varphi\supset\psi)\supset(\Box\varphi\supset\Box\psi) & \text{instance of K}\\
4. & \Box\varphi\supset\Box\psi & \text{modus ponens, 3, 2}
\end{array}
\]
\end{example}

\begin{remark}[Axioms and global hypotheses]
\label{rem:global}
The rules treat the axioms and the hypotheses alike: both are derivable, and necessitation
applies to both (Lemma~\ref{lem:hypaxioms}). Since necessitation applies to them, the
hypotheses are \emph{global} assumptions: they correspond to the premises of the global
consequence relation of~\cite[Def.~1.37]{BlackburnDeRijkeVenema2001}; for instance $\der{\{p\}}{\K}\Box p$ for an
atom $p$. Remark~\ref{rem:globalsem} gives their semantic reading. Hypotheses to which
necessitation does not apply are treated in Sect.~\ref{sec:hilbert-lemmas}.
\end{remark}

\begin{example}
\label{ex:ktd}
Every instance of D is a theorem of \KT{} (\texttt{KT\_D}). Recall that
$\Diamond\varphi$ abbreviates $\neg\Box\neg\varphi$. The derivation uses the derived rules
listed above:
\[
\begin{array}{@{}r@{\quad}l@{\qquad}l@{}}
1. & \Box\neg\varphi\supset\neg\varphi & \text{instance of T}\\
2. & \neg\neg\varphi\supset\neg\Box\neg\varphi & \text{contraposition, 1}\\
3. & \varphi\supset\neg\neg\varphi & \text{double negation introduction}\\
4. & \varphi\supset\Diamond\varphi & \text{transitivity, 3, 2}\\
5. & \Box\varphi\supset\varphi & \text{instance of T}\\
6. & \Box\varphi\supset\Diamond\varphi & \text{transitivity, 5, 4}
\end{array}
\] By Lemma~\ref{lem:mono}(2), $\KD\le\KT$ (\texttt{KT\_of\_KD})
and $\KDB\le\KTB$ (\texttt{KTB\_of\_KDB}), although, over a non-empty type of atoms, \KD{} is not a subset of \KT.
\end{example}

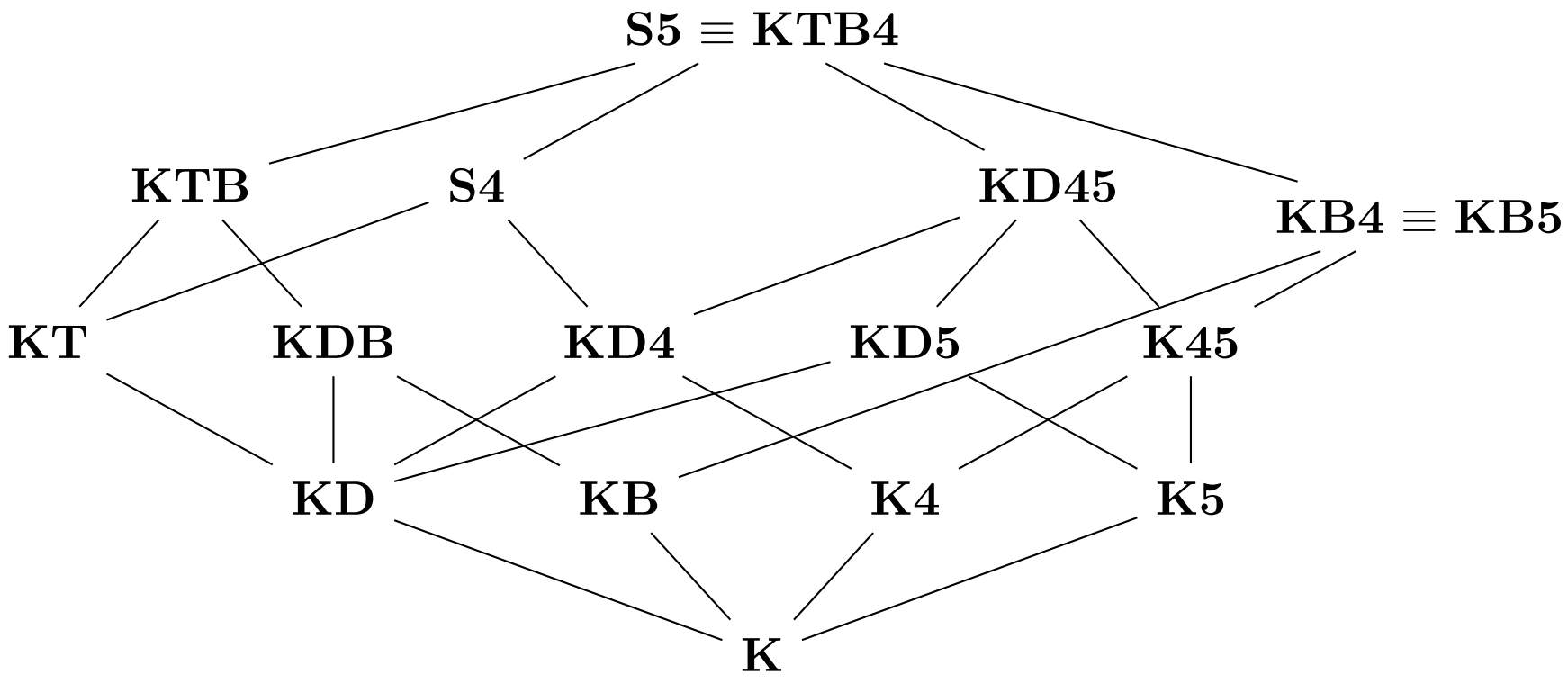
\begin{figure}[t]
\centering
\begin{tikzpicture}[x=1.05cm,y=1.15cm,every node/.style={font=\small}]
\node (K) at (0,0) {\K};
\node (KD) at (-3,1) {\KD};  \node (KB) at (-1,1) {\KB};  \node (K4) at (1,1) {\Kfour};  \node (K5) at (3,1) {\Kfive};
\node (KT) at (-5,2) {\KT};  \node (KDB) at (-3,2) {\KDB}; \node (KD4) at (-1,2) {\KDfour}; \node (KD5) at (1,2) {\KDfive}; \node (K45) at (3,2) {\Kfourfive}; \node (KB4) at (4.6,2.8) {\KBfour{} $\equiv$ \KBfive};
\node (KTB) at (-4,3) {\KTB}; \node (S4) at (-2,3) {\Sfour}; \node (KD45) at (2,3) {\KDfourfive};
\node (S5) at (0,4) {\Sfive{} $\equiv$ \KTBfour};
\foreach \a/\b in {K/KD,K/KB,K/K4,K/K5,KD/KT,KD/KDB,KD/KD4,KD/KD5,KB/KDB,KB/KB4,K4/KD4,K4/K45,K5/KD5,K5/K45,KT/KTB,KT/S4,KDB/KTB,KD4/S4,KD4/KD45,KD5/KD45,K45/KD45,K45/KB4,KTB/S5,S4/S5,KB4/S5,KD45/S5}
  \draw (\a) -- (\b);
\end{tikzpicture}
\caption{The modal cube: the fifteen logics generated by D, T, B, 4 and 5, ordered by
inclusion. An edge joins a logic to a logic directly above it. Two nodes carry two
equivalent presentations, marked by $\equiv$.}
\label{fig:cube}
\end{figure}

The cube consists of fifteen logics, ordered by inclusion as in
Fig.~\ref{fig:cube}; the diagram is that of Garson~\cite[Sect.~8]{sep-logic-modal}. The
formalisations define seventeen of the $32$ presentations, which we call \emph{the seventeen
presentations of the cube}: the fifteen at the nodes of
Fig.~\ref{fig:cube}, and $\KTBfour$ and $\KBfive$, which are second presentations of
\Sfive{} and of \KBfour. Theorems~\ref{thm:presentations}, \ref{thm:strict}
and~\ref{thm:order} establish the diagram formally: each of the remaining fifteen unions is
equivalent to one of the seventeen, and, over a type of atoms with one element, every edge
is a strict inclusion and the order of the fifteen logics is exactly that of the diagram.

\section{Frame classes and soundness}
\label{sec:soundness}

This section assigns a class of frames to each schema and proves the calculi sound for
these classes. Soundness also yields the non-derivability results, from finite
countermodels.

\subsection{Global truth and validity on classes of frames}

\begin{definition}[Global truth; cf.\ {\cite[Def.~1.21]{BlackburnDeRijkeVenema2001}};
  \texttt{GlobalTrue}]
\label{def:global}
A formula $\varphi$ is \emph{globally true} in a model $\langle W,R,V\rangle$ if
$\langle W,R,V\rangle,w\models\varphi$ for every admitted world $w$.
\end{definition}

\begin{definition}[Frames and classes of frames; \texttt{ValidOnFrames},
  \texttt{ValidOnClass}]
\label{def:frames}
A \emph{frame} is a pair $(W,R)$ of a universe and a relation on a type of worlds. A
\emph{class of frames} is a predicate $\Fc$ on the frames of every type of worlds; if
$(W,R)$ satisfies it, we write
$\Fc\,W\,R$ and call $(W,R)$ a \emph{frame in} $\Fc$. A formula $\varphi$ is \emph{valid on}
$\Fc$ \emph{over} a type of worlds if $\varphi$ is globally true in
$\langle W,R,V\rangle$ for every frame $(W,R)$ in $\Fc$ on that type and every valuation
$V$. It is \emph{valid on} $\Fc$ if it is valid on $\Fc$ over every type of worlds;
Remark~\ref{rem:worldtype} states how the two formalisations express this quantification.
A \emph{class of relations} is a class of frames that does not depend on $W$.
\end{definition}

\begin{definition}[Frame conditions; cf.\ {\cite[Sect.~8]{sep-logic-modal}}]
\label{def:conditions}
A relation $R$ is \emph{reflexive} if $R\,x\,x$ for all $x$, \emph{symmetric} if $R\,x\,y$
implies $R\,y\,x$, \emph{transitive} if $R\,x\,y$ and $R\,y\,z$ imply $R\,x\,z$, and
\emph{Euclidean} if $R\,x\,y$ and $R\,x\,z$ imply $R\,y\,z$. An \emph{equivalence frame}
(\texttt{EquivalenceFrame}) is one whose relation is reflexive, symmetric and transitive.
A frame $(W,R)$ is \emph{serial within the universe} (\texttt{SerialOn}) if
\[ \forall x.\ W\,x\rightarrow\exists y.\ W\,y\wedge R\,x\,y . \]
\end{definition}

The first four conditions are those of the entry; they quantify over all worlds of the
type.

\begin{definition}[Class of a presentation]
\label{def:class}
Table~\ref{tab:classes} assigns a frame condition to each schema of the cube. The
\emph{class} of a schema is the class of the frames that satisfy its condition, and the
\emph{class} of a union of schemata is the class of the frames that satisfy the conditions
of all its schemata.
\end{definition}

For instance the class of
\KDfourfive{} is $\lambda W\,R.\ \mathrm{SerialOn}\,W\,R\wedge\mathrm{Transitive}\,R\wedge
\mathrm{Euclidean}\,R$. The formalisations state some classes by an equivalent condition.
The class of \Sfive{} and of \KTBfour{} is the class of
equivalence frames, because the equivalence relations are the reflexive Euclidean
relations (\texttt{equivalenceFrame\_iff\_reflexive\_euclidean}). The class of \KBfour{}
and of \KBfive{} is that of the symmetric transitive relations, which are the symmetric
Euclidean relations.

\begin{table}[t]
\centering
\caption{The frame condition assigned to each schema of the cube.}
\label{tab:classes}
\small
\begin{tabular}{@{}lll@{}}
\toprule
Schema & Frame condition & Name \\
\midrule
D & serial within the universe & \texttt{SerialOn} \\
T & reflexive & \texttt{Reflexive} \\
B & symmetric & \texttt{Symmetric} \\
4 & transitive & \texttt{Transitive} \\
5 & Euclidean & \texttt{Euclidean} \\
\bottomrule
\end{tabular}
\end{table}

\subsection{Existential frame conditions}
\label{sec:serial}

\begin{remark}[Relativisation]
\label{rem:relativisation}
The schema D corresponds to seriality: every world has a successor. In a model with a
universe, seriality of $R$ on the type of worlds does not suffice for the validity of D. A
world may have successors none of which is admitted; then $\Box\varphi$ is true at it and
$\Diamond\varphi$ is false (\texttt{serial\_not\_enough\_for\_D}). The successor that seriality asserts has to be admitted, which
is the condition \texttt{SerialOn}. It depends on the universe, and for this reason
classes of frames are predicates on pairs $(W,R)$ and not on relations. On the full
universe \texttt{SerialOn} is seriality in its usual form, $\forall x\,\exists y.\ R\,x\,y$
(\texttt{serialOn\_full\_iff}).

The conditions for T, B, 4 and 5 are universal: they contain no existential quantifier.
Each of them implies the same condition restricted to the admitted worlds, and by
Remark~\ref{rem:universe} only the admitted worlds matter for truth at an admitted world.
The unrelativised conditions are therefore sufficient for soundness. The canonical models
of Sect.~\ref{sec:acc} satisfy them on the whole type, so completeness holds for them as
well. We therefore keep them in the unrelativised form of the entry.
\end{remark}

\subsection{The soundness theorem}

\begin{definition}[Soundness of a presentation; \texttt{SchemaSoundOnP}\,/
  \,\texttt{SchemaSoundOn}]
\label{def:sound}
A presentation $Ax$ is \emph{sound for} a class of frames $\Fc$ if every member of $Ax$ is
valid on $\Fc$.
\end{definition}

\begin{lemma}[\texttt{D\_sound}, \ldots, \texttt{Five\_sound}; \texttt{K\_sound}, \ldots,
  \texttt{KD45\_sound}]
\label{lem:schemasound}
Each schema of Table~\ref{tab:classes} is sound for the class of frames that satisfy its
condition. Each of the seventeen presentations of the cube is sound for
its class.
\end{lemma}
\begin{proof}
For a schema, by the semantics of the box; for D the successor that \texttt{SerialOn}
provides is admitted. For a presentation, by the lemma for each of its schemata.
\end{proof}

\begin{theorem}[Soundness; \texttt{soundness\_on}]
\label{thm:soundness}
Let $Ax$ be sound for $\Fc$, let $(W,R)$ be a frame in $\Fc$, and let $V$ be a valuation
such that every member of $\Gamma$ is globally true in $\langle W,R,V\rangle$. If
$\der{\Gamma}{Ax}\varphi$, then $\varphi$ is globally true in $\langle W,R,V\rangle$.
\end{theorem}
\begin{proof}
By induction on the derivation. Global truth is the invariant that the case of
necessitation requires: if $\varphi$ is true at all admitted worlds, so is $\Box\varphi$.
\end{proof}

The theorem for classes of relations (\texttt{soundness}) is a special case. In
particular, a theorem of $Ax$ is valid on every class for which $Ax$ is sound.

\begin{corollary}[Non-derivability; \texttt{not\_deriv\_of\_\allowbreak counterexample\_on}]
\label{cor:nonderiv}
Let $Ax$ be sound for $\Fc$, let $(W,R)$ be a frame in $\Fc$, and let $V$ be a valuation.
If some world $w$ admitted by $W$ satisfies $\langle W,R,V\rangle,w\not\models\varphi$, then
$\varphi$ is not a theorem of $Ax$.
\end{corollary}

\begin{example}
\label{ex:counter}
The instance $\Box p\supset p$ of T is not a theorem of \K: on the frame with two worlds
$w_1$, $w_2$ and the single edge $w_1\to w_2$, with $p$ true at $w_2$ only, $\Box p$ is
true at $w_1$ and $p$ is false there. With $p$ true at $w_1$ only, the same frame refutes
$p\supset\Box p$. The
instance of D at $p$ is refuted on the frame with one world and the empty relation. The
instance of T at $p$ is refuted on the frame with the edges $w_1\to w_2$ and $w_2\to w_2$. This
frame is serial, transitive and Euclidean, so T is not derivable in \KDfourfive.
\end{example}

\begin{remark}[Axioms and hypotheses, semantically]
\label{rem:globalsem}
Axioms and hypotheses differ in their semantics. The axioms determine the logic: soundness
requires them to be valid on a class of frames, that is, true under every valuation. The
hypotheses are assumptions about one model: by Theorem~\ref{thm:soundness} they need only
be globally true in it. The deduction theorem fails for derivability from hypotheses: we
have $\der{\{p\}}{\K}\Box p$ by necessitation, whereas $p\supset\Box p$ is not a theorem of
\K{} by Example~\ref{ex:counter}
(\texttt{deduction\_theorem\_failsP}\,/\,\texttt{deduction\_theorem\_fails}).
\end{remark}

\begin{remark}[Finding countermodels]
\label{rem:nitpick}
The test theories of the entry contain statements that \texttt{nitpick} refutes and
that are left unproved. With Corollary~\ref{cor:nonderiv} each such countermodel, once
written down, yields a theorem of non-derivability. Both formalisations define nine finite
frames on types with one, two and three elements for this purpose, with the same names;
the test theories add five further finite unimodal frames in \Isa{} and seven in \Lean.
Sect.~\ref{sec:logics} uses them to separate the logics. In \Isa{} the countermodels can
be found automatically (Sect.~\ref{sec:parallel}).
\end{remark}

\section{Model existence}
\label{sec:acc}

Completeness is proved by the method of abstract consistency classes. The method goes back
to Smullyan~\cite{Smullyan1963,Smullyan1968}, was carried to type theory by Andrews~\cite{Andrews71}, to modal logics by Fitting~\cite{Fitting1983}, and to higher-order logic
with extensionality by Benzm\"uller, Brown and Kohlhase~\cite{BKK2004}, whom we abbreviate
as \BBK.

This section defines these classes and proves one model existence theorem. The theorem does
not refer to a calculus: it holds for every abstract consistency class, and
Sects.~\ref{sec:completeness} and~\ref{sec:tableau} apply it to the Hilbert and to the
tableau calculi. It does not assume the saturation condition of
Definition~\ref{def:acc}, which the tableau calculi are not known to satisfy beforehand
(Remark~\ref{rem:acc}).

\subsection{Abstract consistency classes}

For a set $S$ of formulas we write $S^{\Box}$ for its \emph{box projection}
$\{\varphi\mid\Box\varphi\in S\}$ (\texttt{boxProj}).

\begin{definition}[Abstract consistency class; cf.\ {\cite[Defs.~6.1, 6.5 and~6.7]{BKK2004}},
  {\cite[Ch.~2, \S5]{Fitting1983}}]
\label{def:acc}
Let $Ax$ be a presentation. A collection $\ACC$ of sets of formulas is an \emph{abstract
consistency class for} $Ax$ if it is closed under subsets, has \emph{finite character}
(a set belongs to $\ACC$ whenever all its finite subsets do), and for every $S\in\ACC$:
\begin{description}
\item[\normalfont(\texttt{atom})] there is no atom $a$ with $a\in S$ and $\neg a\in S$;
\item[\normalfont(\texttt{negneg})] if $\neg\neg\varphi\in S$, then
  $S\cup\{\varphi\}\in\ACC$;
\item[\normalfont(\texttt{imp})] if $\varphi\supset\psi\in S$, then
  $S\cup\{\neg\varphi\}\in\ACC$ or $S\cup\{\psi\}\in\ACC$;
\item[\normalfont(\texttt{negimp})] if $\neg(\varphi\supset\psi)\in S$, then
  $S\cup\{\varphi,\neg\psi\}\in\ACC$;
\item[\normalfont(\texttt{box})] if $\neg\Box\varphi\in S$, then
  $S^{\Box}\cup\{\neg\varphi\}\in\ACC$;
\item[\normalfont(\texttt{ax})] if $\varphi\in Ax$, then $S\cup\{\varphi\}\in\ACC$.
\end{description}
The class is \emph{saturated}~\cite[Def.~6.13]{BKK2004} if moreover, for every $S\in\ACC$
and every formula $\varphi$, $S\cup\{\varphi\}\in\ACC$ or $S\cup\{\neg\varphi\}\in\ACC$
(\texttt{sat}).
\end{definition}

\begin{figure}[t]
\begin{lstlisting}
locale IsACC0 =
  fixes Ax :: "'a Schema" and C :: "'a FormulaSetP ⇒ bool"
  assumes subset:  "C S ⟹ Subset T S ⟹ C T"
    and compact: "(⋀L. (∀χ. χ ∈ L ⟶ S χ) ⟹ C (ofList L)) ⟹ C S"
    and atom:    "C S ⟹ ¬ (S (aᵈ) ∧ S (¬ᵈ(aᵈ)))"
    and negneg:  "C S ⟹ S (¬ᵈ(¬ᵈφ)) ⟹ C (insert S φ)"
    and imp:     "C S ⟹ S (φ ⊃ᵈ ψ) ⟹ C (insert S (¬ᵈφ)) ∨ C (insert S ψ)"
    and negimp:  "C S ⟹ S (¬ᵈ(φ ⊃ᵈ ψ)) ⟹ C (insert (insert S φ) (¬ᵈψ))"
    and box:     "C S ⟹ S (¬ᵈ(□ᵈφ)) ⟹ C (insert (boxProj S) (¬ᵈφ))"
    and ax:      "C S ⟹ Ax φ ⟹ C (insert S φ)"

locale IsACC = IsACC0 +
  assumes sat:   "C S ⟹ C (insert S φ) ∨ C (insert S (¬ᵈφ))"
\end{lstlisting}
\caption{Abstract consistency classes (\texttt{IsACC0}) and saturated abstract
consistency classes (\texttt{IsACC}) as \Isa{} locales. \texttt{insert}, \texttt{ofList} and \texttt{boxProj}
are operations on predicates on formulas, and \texttt{Subset} is inclusion;
$\bigwedge$ is the universal quantifier of the meta-logic. \Lean{} has the two structures
\texttt{IsACC}$_0$ and \texttt{IsACC} with the same fields.}
\label{fig:acc}
\end{figure}

\begin{remark}
\label{rem:acc}
The conditions (\texttt{atom}) to (\texttt{box}) are Smullyan's conditions for the
propositional connectives in uniform notation~\cite{Smullyan1968} and Fitting's condition
for $\Box$ in \K{}~\cite[Ch.~2, \S5]{Fitting1983}. Condition (\texttt{ax}) makes the members of $Ax$
available; it is the only place where the class refers to the logic. It corresponds to
Fitting's notion of a consistency property that is \emph{compatible} with a set $B$ of
formulas, for which his strong model existence theorem provides a model in which the members
of $B$ hold at every world~\cite[Ch.~2, \S5]{Fitting1983}. Closure under subsets
is part of the definition in~\cite{BKK2004} as well. Finite character, which~\cite{BKK2004} call compactness and assume separately, is included here because the
classes of Sects.~\ref{sec:completeness} and~\ref{sec:tableau} have it by construction.
Saturation is Smullyan's \emph{synthetic} condition. For the class induced by a sequent
calculus, showing saturation corresponds to showing cut elimination~\cite[Remark~6.15]{BKK2004}; Sect.~\ref{sec:tableau} uses the same correspondence for
tableaux. Remark~\ref{rem:saturation} lists the results of this section that assume
saturation.
\end{remark}

\begin{lemma}[\texttt{not\_both}\,/\,\texttt{IsACC}$_0$\texttt{.not\_both}]
\label{lem:notboth}
No member of an abstract consistency class contains a formula together with its negation.
\end{lemma}
\begin{proof}
By induction on the formula, with (\texttt{atom}) for atoms, (\texttt{negneg}) for
negations, (\texttt{negimp}) and (\texttt{imp}) for implications, and (\texttt{box}) for
boxed formulas.
\end{proof}

\begin{definition}[Maximal member; \texttt{Maximal}]
\label{def:maximal}
A member $H$ of $\ACC$ is \emph{maximal} if $H\cup\{\varphi\}\in\ACC$ implies $\varphi\in H$,
for every formula $\varphi$.
\end{definition}

\begin{lemma}
\label{lem:maximal}
Let $H$ be a maximal member of an abstract consistency class for $Ax$. Then:
\begin{enumerate}
\item $Ax\subseteq H$;
\item if $\neg\neg\varphi\in H$, then $\varphi\in H$;
\item if $\varphi\supset\psi\in H$, then $\neg\varphi\in H$ or $\psi\in H$;
\item if $\neg(\varphi\supset\psi)\in H$, then $\varphi\in H$ and $\neg\psi\in H$;
\item if $\varphi\supset\psi\in H$ and $\varphi\in H$, then $\psi\in H$;
\item if the class is saturated, then $\varphi\in H$ or $\neg\varphi\in H$ for every
  formula $\varphi$.
\end{enumerate}
\end{lemma}

\begin{lemma}[Lindenbaum; \texttt{lindenbaum}$_0$]
\label{lem:lindenbaum}
Every member of an abstract consistency class is a subset of a maximal member.
\end{lemma}
\begin{proof}
By Zorn's lemma~\cite{Zorn1935}, applied to the members of $\ACC$ that contain the given
set. The union of a chain of members belongs to $\ACC$ by finite character, since every
finite subset of the union is a subset of one member of the chain
(\texttt{list\_subset\_chain}).
\end{proof}

The lemma \texttt{subset\_Zorn} of the \Isa{} library is stated for sets, not for predicates
ordered by pointwise implication, and the core library of \Lean{} has no Zorn's lemma. Both
formalisations therefore prove it by a Bourbaki--Witt argument~\cite{Bourbaki49,Witt51} (\texttt{zornP}\,/\,\texttt{zorn}) over an arbitrary carrier type.
The only choice principle used is classical choice. No statement of either formalisation
assumes that the atoms are countable. The construction of a maximal set along an
enumeration of the formulas~\cite[Lemma~4.17]{BlackburnDeRijkeVenema2001} would need countably many atoms, and the transfinite
construction of~\cite[Lemma~6.32]{BKK2004} a well-ordering of the formulas.

\subsection{The canonical model}

\begin{definition}[Canonical model; cf.\ {\cite[Def.~4.18 and Lemma~4.19]{BlackburnDeRijkeVenema2001}};
  \texttt{canonR}, \texttt{canonV}]
\label{def:canonical}
Let $\ACC$ be an abstract consistency class. The worlds of the \emph{canonical model} of
$\ACC$ are sets of formulas, and its admitted worlds are the maximal members of $\ACC$. Its
relation, the \emph{canonical relation} $R_{\ACC}$ of $\ACC$, is given for admitted worlds
$H$ and $H'$ by
\[ H\mathrel{R_{\ACC}}H' \iff H^{\Box}\subseteq H' , \]
that is, every formula $\varphi$ with $\Box\varphi\in H$ belongs to $H'$. An atom $a$ is
true at $H$ if and only if $a\in H$. The \emph{canonical frame} of $\ACC$ is the frame of
its canonical model.
\end{definition}

The definition leaves open which sets of formulas other than the maximal members are
worlds; the two formalisations differ in this.

\begin{remark}[Formalisation]
\label{rem:canonical}
In \Lean{} the type of worlds of the canonical model is the subtype of the maximal members
of $\ACC$, and the universe is full. In \Isa{} the type of worlds is the type
$\mathtt{'a\ FormulaSetP}$ of all sets of formulas, and the maximal members form the
universe. The frame conditions of Definition~\ref{def:conditions} quantify over all
elements of the type, including the sets that are not maximal. The \Isa{} definition
therefore lets every such set be related to itself and to nothing else:
\begin{lstlisting}
definition canonR :: "('a FormulaSetP ⇒ bool) ⇒ ('a FormulaSetP) Relation"
  where "canonR C H H' ≡
    (Maximal C H ∧ Maximal C H' ∧ Subset (boxProj H) H') ∨ (¬ Maximal C H ∧ H' = H)"
\end{lstlisting}
With this definition the conditions of Table~\ref{tab:classes} hold trivially at the sets
that are not maximal, and no maximal set is related to a set that is not maximal. On the
admitted worlds the relation is that of Definition~\ref{def:canonical}. In \Isa, the
statements about the canonical frame below whose condition mentions the universe, that is
seriality and the conditions of Table~\ref{tab:extschemata}
(Sect.~\ref{sec:extensions}), are proved for the universe of the maximal
members and also for the full universe of the type; the second form holds because of the
self-loops. The conditions for T, 4, B and 5 do not mention the universe and are proved on
the whole type.
\end{remark}

\begin{theorem}[Truth lemma; \texttt{truth\_lemma}$_0$]
\label{thm:truth}
Let $H$ be a maximal member of an abstract consistency class $\ACC$ and let $M$ be the
canonical model of $\ACC$. For every formula $\varphi$: if $\varphi\in H$ then
$M,H\models\varphi$, and if $\neg\varphi\in H$ then $M,H\not\models\varphi$.
\end{theorem}
\begin{proof}
Both statements are proved simultaneously by induction on $\varphi$, with
Lemma~\ref{lem:maximal}. For $\neg\Box\varphi\in H$, the set $H^{\Box}\cup\{\neg\varphi\}$
belongs to $\ACC$ by (\texttt{box}). By Lemma~\ref{lem:lindenbaum} it is a subset of a
maximal member $H'$, which is an admitted world with $H\mathrel{R_{\ACC}}H'$ and
$\neg\varphi\in H'$; by the induction hypothesis $\varphi$ is false at $H'$.
\end{proof}

The theorem states two implications, one for $\varphi\in H$ and one for $\neg\varphi\in
H$, and not the equivalence of $\varphi\in H$ and $M,H\models\varphi$. Without saturation a
maximal member need not contain $\varphi$ or $\neg\varphi$, and the implications do not
yield the equivalence.
For a saturated class, $\varphi\in H$ or $\neg\varphi\in H$ by Lemma~\ref{lem:maximal}, and
the two implications give the equivalence (\texttt{mem\_iff\_canonEval}).

\begin{theorem}[Model existence; cf.\ {\cite[Thm.~6.34]{BKK2004}};
  \texttt{model\_existence}$_0$]
\label{thm:modelexistence}
Let $\ACC$ be an abstract consistency class and $S\in\ACC$. Then there is an admitted
world of the canonical model of $\ACC$ at which all members of $S$ are true.
\end{theorem}
\begin{proof}
By Lemma~\ref{lem:lindenbaum} and Theorem~\ref{thm:truth}.
\end{proof}

\begin{proposition}[Canonical frame conditions]
\label{prop:canonframe}
Let $\ACC$ be a saturated abstract consistency class for $Ax$. The canonical relation of
$\ACC$ is reflexive if $Ax$ contains all instances of T, transitive if it contains all
instances of 4, symmetric if it contains all instances of B, and Euclidean if it contains
all instances of 5. If $Ax$ contains all instances of D, the canonical frame is serial
within the universe. (In \Isa: \texttt{canonRP\_reflexive}, \texttt{canonRP\_transitive},
\texttt{canonRP\_symmetric}, \texttt{canonRP\_euclidean}, \texttt{canonRP\_serialOn}; in
\Lean: \texttt{canonR\_reflexive}, \texttt{canonR\_transitive}, \texttt{canonR\_symmetric},
\texttt{canonR\_euclidean}, \texttt{canonR\_serial}.)
\end{proposition}
\begin{proof}
For T, 4, B and D these are the usual arguments~\cite[Theorems~4.27 and~4.28]{BlackburnDeRijkeVenema2001}, carried out
with Lemma~\ref{lem:maximal}; the argument for 5 is similar. For B and 5 the central step is that no maximal member
contains both $\Box\varphi$ and $\Diamond\neg\varphi$. For D, let $H$ be maximal. If there
is no atom, there are no formulas; every set of formulas is empty, and every admitted world
is related to itself (this case arises only in \Lean, whose types may be empty). Otherwise
let $a$ be an atom. The instance $\Box a\supset\neg\Box\neg a$ of D belongs to $H$ by
Lemma~\ref{lem:maximal}(1), so $H$ contains $\neg\Box a$ or $\neg\Box\neg a$ by
Lemma~\ref{lem:maximal}(3). In both cases
some formula $\neg\Box\chi$ belongs to $H$, and by (\texttt{box}) and
Lemma~\ref{lem:lindenbaum} the set $H^{\Box}\cup\{\neg\chi\}$ is a subset of a maximal
member, which is an admitted successor of $H$.
\end{proof}

In \Isa{} the canonical relation is, in addition, serial on the whole type, by
Remark~\ref{rem:canonical}; the statement for the admitted worlds is
\texttt{canonRP\_serialOn}.

\begin{remark}[Use of saturation]
\label{rem:saturation}
The Lindenbaum lemma, the truth lemma and the model existence theorem
(Lemma~\ref{lem:lindenbaum}, Theorems~\ref{thm:truth} and~\ref{thm:modelexistence}) hold
for every abstract consistency class. Saturation is used in this section in three places:
in Lemma~\ref{lem:maximal}(6), in the equivalence form of the truth lemma
(\texttt{mem\_iff\_canonEval}), and in the cases of B and 5 of
Proposition~\ref{prop:canonframe}. The cases of T and 4 of that proposition hold without
saturation. The case of D does not need it either, as the proof above shows, but its formal
statements (\texttt{canonRP\_serialOn}, \texttt{canonR\_serial}) assume it, and the \Lean{}
proof uses Lemma~\ref{lem:maximal}(5) and~(6) where the proof above uses
Lemma~\ref{lem:maximal}(3).
\end{remark}

\section{Completeness of the Hilbert calculi}
\label{sec:completeness}

This section applies the model existence theorem to the Hilbert calculi. The consistent
sets of a calculus form an abstract consistency class (Theorem~\ref{thm:consistentacc});
completeness and strong completeness follow.

\subsection{Local consequence}
\label{sec:hilbert-lemmas}

Consistency of a set of formulas (Definition~\ref{def:consistent}) is defined from a
finitary consequence relation that has a deduction theorem. Derivability from hypotheses is
not such a relation: its hypotheses are global, and the deduction theorem fails for it
(Remarks~\ref{rem:global} and~\ref{rem:globalsem}). This subsection defines the relation
that is used instead.

\begin{definition}[Local consequence; \texttt{impListP}\,/\,\texttt{impList}]
\label{def:implist}
For a list $L=[\chi_1,\ldots,\chi_n]$ of formulas and a formula $\varphi$, let
\[ \mathrm{impList}\,L\,\varphi := \chi_n\supset(\cdots\supset(\chi_1\supset\varphi)\cdots), \]
defined by $\mathrm{impList}\,[]\,\varphi=\varphi$ and
$\mathrm{impList}\,(\chi\mathbin{\#}L)\,\varphi=\mathrm{impList}\,L\,(\chi\supset\varphi)$.
We write $L\lder{Ax}\varphi$, and say that $\varphi$ is a \emph{local consequence} of
$L$, if $\thm{Ax}\mathrm{impList}\,L\,\varphi$.
\end{definition}

The hypothesis at the head of the list is the innermost antecedent, so that
$(\chi\mathbin{\#}L)\lder{Ax}\varphi$ and $L\lder{Ax}\chi\supset\varphi$ are the same
statement; this is the deduction theorem for local consequence.

\begin{lemma}
\label{lem:local}
For every presentation $Ax$:
\begin{enumerate}
\item every theorem of $Ax$ and every member of $L$ is a local consequence of $L$, local
  consequence is closed under modus ponens, and if every member of $L$ is a member of
  $L'$, then $L\lder{Ax}\varphi$ implies $L'\lder{Ax}\varphi$;
\item if $L\lder{Ax}\neg\neg\varphi$, then $L\lder{Ax}\varphi$ (double negation
  elimination); if $L\lder{Ax}\varphi\supset\psi$, then
  $L\lder{Ax}\neg\psi\supset\neg\varphi$ (contraposition); if
  $L\lder{Ax}\varphi\supset\psi$ and $L\lder{Ax}\varphi\supset\neg\psi$, then
  $L\lder{Ax}\neg\varphi$ (reductio ad absurdum);
\item if $L\lder{Ax}\varphi$, then
  $(\mathrm{map}\,\Box\,L)\lder{Ax}\Box\varphi$ (\texttt{impListP\_box}\,/
  \,\texttt{impList\_box}).
\end{enumerate}
\end{lemma}

Part~(1) covers weakening, contraction and permutation of the hypotheses. Parts~(1)
and~(2) use H1--H3 and modus ponens only; part~(3) uses necessitation and K in addition.
Together they provide the
propositional reasoning that~\cite[Lemma~7.5]{BKK2004} obtains from a calculus of natural
deduction.

\subsection{Consistent sets}

\begin{definition}[Consistency; \texttt{ConsistentP}\,/\,\texttt{Consistent}]
\label{def:consistent}
A set $S$ of formulas is \emph{inconsistent} in the calculus of $Ax$ if there are a list
$L$ of members of $S$ and a formula $\varphi$ with $L\lder{Ax}\varphi$ and
$L\lder{Ax}\neg\varphi$. Otherwise $S$ is \emph{consistent}.
\end{definition}

\begin{theorem}[cf.\ {\cite[Lemma~7.5]{BKK2004}}; \texttt{consistent\_acc}]
\label{thm:consistentacc}
For every presentation $Ax$, the consistent sets of the calculus of $Ax$ form a saturated
abstract consistency class for $Ax$.
\end{theorem}
\begin{proof}
Closure under subsets and finite character hold because inconsistency is witnessed by a
finite list. If $S\cup\{\varphi\}$ is inconsistent, then $\neg\varphi$ is a local
consequence of a list of members of $S$, by Lemma~\ref{lem:local}(1) and reductio; dually,
if $S\cup\{\neg\varphi\}$ is inconsistent, then $\varphi$ is such a consequence. The
conditions (\texttt{atom}), (\texttt{negneg}), (\texttt{negimp}), (\texttt{ax}) and (\texttt{sat}) follow
directly, and (\texttt{imp}) follows with the theorem
$\varphi\supset((\varphi\supset\psi)\supset\psi)$. For (\texttt{box}), suppose that
$\neg\Box\varphi\in S$ and that $S^{\Box}\cup\{\neg\varphi\}$ is inconsistent. Then
$L\lder{Ax}\varphi$ for a list $L$ of members of $S^{\Box}$, hence
$(\mathrm{map}\,\Box\,L)\lder{Ax}\Box\varphi$ by Lemma~\ref{lem:local}(3). All members of
$\mathrm{map}\,\Box\,L$ belong to $S$, and so does $\neg\Box\varphi$. The list of
$\neg\Box\varphi$ and the members of $\mathrm{map}\,\Box\,L$ therefore witnesses that $S$ is
inconsistent.
\end{proof}

\subsection{Completeness and strong completeness}

\begin{definition}[Canonical frame of a presentation]
\label{def:canonAx}
Let $Ax$ be a presentation and $\ACC_{Ax}$ the class of the consistent sets of the calculus
of $Ax$. A set of formulas is \emph{maximal consistent} in the calculus of $Ax$ if it is a
maximal member of $\ACC_{Ax}$. The \emph{canonical model}, the \emph{canonical relation}
and the \emph{canonical type of worlds} of $Ax$ are the canonical model of $\ACC_{Ax}$, its
relation and its type of worlds. The \emph{canonical frame of} $Ax$ consists of the full
universe of the canonical type of worlds and of the canonical relation of $Ax$.
\end{definition}

In \Lean{} the canonical frame of $Ax$ is the frame of the canonical model. In \Isa, whose canonical model has the maximal sets as its
universe, the two frames differ only at the sets that are not maximal, which are related
only to themselves (Remark~\ref{rem:canonical}).

\begin{theorem}[Completeness; \texttt{completeness\_of\_frames}]
\label{thm:completeness}
Let $\Fc$ be a class of frames to which the canonical frame of $Ax$ belongs. If $\varphi$
is valid on $\Fc$ over the canonical type of worlds of $Ax$, then $\thm{Ax}\varphi$.
\end{theorem}
\begin{proof}
If $\varphi$ is not a theorem of $Ax$, then $\{\neg\varphi\}$ is consistent, by reductio
and double negation elimination. By Theorems~\ref{thm:consistentacc}
and~\ref{thm:modelexistence}, $\neg\varphi$ is true at a maximal set of the canonical
model. Truth there does not change when the universe is replaced by the full one, since the
canonical relation leads from a maximal set only to maximal sets
(\texttt{canonEval\_full\_iff} in \Isa). The model with the full universe has the canonical
frame of $Ax$, which belongs to $\Fc$.
\end{proof}

\begin{corollary}[Soundness and completeness for the cube; \texttt{K\_iff}, \ldots,
  \texttt{KB5\_iff}]
\label{cor:cube}
For each of the seventeen presentations $Ax$ of the cube, with $\Fc$ its
class of frames, $\thm{Ax}\varphi$ holds if and only if $\varphi$ is valid on $\Fc$. For
instance,
\begin{align*}
\thm{\Sfive}\varphi &\iff \varphi \text{ is valid on the equivalence frames},\\
\thm{\KDfourfive}\varphi &\iff \varphi \text{ is valid on the transitive Euclidean frames}\\
  &\phantom{{}\iff{}} \text{that are serial within the universe.}
\end{align*}
\end{corollary}
\begin{proof}
By Theorem~\ref{thm:soundness}, Lemma~\ref{lem:schemasound},
Theorem~\ref{thm:completeness} and Proposition~\ref{prop:canonframe}.
\end{proof}

\begin{remark}[The type of worlds]
\label{rem:worldtype}
Completeness requires a type of worlds on which the canonical model can be built.
Validity on $\Fc$ in Theorem~\ref{thm:completeness} is validity over the canonical type of
worlds; at the type $\mathtt{w}$ of the entry completeness is not provable
(Sect.~\ref{sec:poly}). In \Lean, the right-hand sides of Corollary~\ref{cor:cube} quantify over all types
of worlds at the universe level of the type of atoms. In \Isa, a statement cannot quantify
over types: soundness is proved for every type of worlds, and the equivalences of
Corollary~\ref{cor:cube} are stated at the canonical type of worlds
(Sect.~\ref{sec:parallel}).
\end{remark}

\begin{theorem}[Strong completeness; \texttt{strong\_completeness\_of\_class}]
\label{thm:strong}
Let $\Fc$ be a class of relations that contains the canonical relation of
$Ax\cup\Gamma$. If $\varphi$ is globally true in every model over the canonical type of
worlds of $Ax\cup\Gamma$ whose relation is in
$\Fc$ and in which all members of $\Gamma$ are globally true, then
$\der{\Gamma}{Ax}\varphi$.
\end{theorem}
\begin{proof}
Suppose that $\varphi$ is not a theorem of $Ax\cup\Gamma$. Then $\{\neg\varphi\}$ is
consistent in the calculus of $Ax\cup\Gamma$, and Theorem~\ref{thm:modelexistence} gives a
maximal set of the canonical model of $Ax\cup\Gamma$ at which $\varphi$ is false. By
Lemma~\ref{lem:maximal}(1) every maximal set contains $\Gamma$, and by
Theorem~\ref{thm:truth} every member of $\Gamma$ is therefore true at every maximal set; so
$\Gamma$ is globally true in that model, whose relation is in $\Fc$; this contradicts the hypothesis. Hence
$\thm{Ax\cup\Gamma}\varphi$, and $\der{\Gamma}{Ax}\varphi$ by Lemma~\ref{lem:hypaxioms}.
\end{proof}

Theorem~\ref{thm:strong} is the converse of Theorem~\ref{thm:soundness} at the canonical
type of worlds of $Ax\cup\Gamma$. Where the two completeness theorems have to be
distinguished, we call Theorem~\ref{thm:completeness}, which has no hypotheses, \emph{weak}
completeness. Strong completeness is also proved for classes of frames
(\texttt{strong\_\allowbreak completeness\_\allowbreak of\_\allowbreak frames}); that version refers to
the frame of the canonical model of $Ax\cup\Gamma$, which has the full universe in \Lean{}
and the universe of the maximal sets in \Isa. The calculi of the cube are strongly complete
in this sense: the consistent sets of $Ax\cup\Gamma$ form a saturated abstract consistency
class for $Ax$, so that Proposition~\ref{prop:canonframe} applies to their canonical
relation (for example \texttt{K5\_strong\_complete} and \texttt{KDB\_strong\_complete}). For
local consequence the analogous result is the following.

\begin{theorem}[Local strong completeness;
  \texttt{local\_strong\_\allowbreak completeness\_of\_class}]
\label{thm:localstrong}
Let $\Fc$ be a class of
relations on the canonical type of worlds of $Ax$ that contains the canonical relation of
$Ax$. Suppose that, in every model with the full universe whose relation is in $\Fc$,
$\varphi$ is true at every world at which all members of $\Gamma$ are true. Then
$L\lder{Ax}\varphi$ for a list $L$ of members of $\Gamma$.
\end{theorem}
\begin{proof}
If there is no such list, $\Gamma\cup\{\neg\varphi\}$ is consistent, and
Theorems~\ref{thm:consistentacc} and~\ref{thm:modelexistence} give a world at which all
members of $\Gamma$ are true and $\varphi$ is false.
\end{proof}

In~\cite[Def.~4.10]{BlackburnDeRijkeVenema2001} strong completeness is formulated for local
consequence. In that terminology Theorem~\ref{thm:localstrong} is strong completeness, and
Theorem~\ref{thm:strong} is its counterpart for global hypotheses.

\section{Transfer to the shallow embeddings}
\label{sec:shallow}

The shallow embeddings have no datatype of formulas, and no syntactic calculus operates on
them directly, since a formula is identified with its denotation. Soundness and completeness nevertheless carry over to them, through the
faithfulness theorems in their polymorphic form (Sect.~\ref{sec:poly}). This is the main
result of the paper, the dashed arrows of Fig.~\ref{fig:architecture} (RQ2). The theorem is
stated for an arbitrary presentation; Sect.~\ref{sec:logics} instantiates it for the
twenty logics.

\begin{theorem}[Transfer; \texttt{iff\_maxValid\_of\_frames}, \texttt{iff\_minValid\_of\_frames}]
\label{thm:shallow}
Let $Ax$ be sound for a class of frames $\Fc$, and let the canonical frame of $Ax$ be a
frame in $\Fc$. Then, for every formula $\varphi$, with $W$, $R$, $V$ and $w$ ranging over
the canonical type of worlds in \Isa{} and over all types of worlds of one universe level
in \Lean{} (Remark~\ref{rem:worldtype}),
\begin{align*}
\thm{Ax}\varphi &\iff \forall W\,R\,V\,w.\ \Fc\,W\,R\rightarrow W\,w\rightarrow
  \maxt{\varphi}\,W\,R\,V\,w ,\\
\thm{Ax}\varphi &\iff \forall R\,V\,w.\ \Fc\,\Wd\,R\rightarrow \mint{\varphi}_{R,V}\,w ,
\end{align*}
where $\Wd$ is the full universe.
\end{theorem}
\begin{proof}
From left to right by Theorem~\ref{thm:soundness} and Theorem~\ref{thm:faithful}; from
right to left by Theorem~\ref{thm:faithful} and Theorem~\ref{thm:completeness}. The second
equivalence needs completeness for models with the full universe, because the minimal
shallow embedding has no universe. In \Lean{} the canonical model has the full universe
(Remark~\ref{rem:canonical}). In \Isa{} it does not, and one more step is needed: truth at
an admitted world of the canonical model does not change when the universe is replaced by
the full one. The reason is that the canonical relation does not lead from an admitted
world to one that is not admitted (\texttt{canonEval\_full\_iff}).
\end{proof}

Theorem~\ref{thm:shallow} gives a user of a shallow embedding a sound and complete
calculus; in \Isa{} completeness holds at the canonical type of worlds. To show that the
translation of $\varphi$ is valid on the frames of a logic, it suffices to derive $\varphi$
in the calculus of that logic. To show that $\varphi$ is not derivable, it suffices to
refute its translation on one frame of the logic (Corollary~\ref{cor:nonderiv} and
Theorem~\ref{thm:faithful}). The formal statements differ in one hypothesis: in \Lean{} the
presentation is assumed sound for $\Fc$ over every type of worlds of the universe level, and
in \Isa, where all models of the statement are over the canonical type of worlds, over that
type only.

The directions from derivability to shallow validity hold at
every type of worlds; they are stated separately for \K{} (\texttt{K\_maxValid},
\texttt{K\_minValid}) and for \Sfive{} (\texttt{S5\_minValid}). The versions for classes of
relations are \texttt{iff\_maxValid\_of\_class} and \texttt{iff\_minValid\_of\_class}.

The theorem is instantiated for each of the twenty logics of Sect.~\ref{sec:logics}
(for \K{} and the minimal shallow embedding as the two directions \texttt{K\_minValid} and
\texttt{K\_of\_minValid}), and
for \GL{} the two equivalences follow from Theorem~\ref{thm:gl} and faithfulness. For instance, a formula
$\varphi$ is a theorem of \KD{} if and only if $\maxt{\varphi}\,W\,R\,V\,w$ holds for all
frames that are serial within the universe and all admitted worlds. It is a theorem of \KD{}
if and only if $\mint{\varphi}_{R,V}\,w$ holds for all serial relations $R$, all $V$ and
all $w$.

\begin{remark}[The embeddings of the entry]
\label{rem:entry}
Theorem~\ref{thm:shallow} is stated for the polymorphic embeddings. For the embeddings of
the entry it cannot be proved (Sect.~\ref{sec:poly}, reason~(1)), and for the minimal one
it cannot be stated (reason~(2)); they are the
polymorphic embeddings at the type $\mathtt{w}$ and for the constants $R$ and $V$.
\end{remark}

\section{Twenty logics}
\label{sec:logics}

This section applies the results of Sects.~\ref{sec:soundness} to~\ref{sec:shallow} to
twenty logics: the fifteen logics of the modal cube (Sect.~\ref{sec:countermodels}) and
five further logics (Sect.~\ref{sec:extensions}). The twenty logics have twenty-two
presentations, because \Sfive{} and \KBfour{} have two each.

\subsection{The modal cube}
\label{sec:countermodels}

\begin{theorem}[Equivalent presentations]
\label{thm:presentations}
The following equivalences hold.
\begin{enumerate}
\item $\Sfive\equiv\KTBfour$ and $\KBfour\equiv\KBfive$ (\texttt{S5\_iff\_KTB4},
  \texttt{KB5\_iff\_KB4}).
\item Each of the fifteen unions of D, T, B, 4 and 5 that is not among the seventeen
  presentations of the cube is equivalent to one of them: the unions of T
  and D, of D, T and B, and of D, T and 4 are equivalent to \KT, \KTB{} and \Sfour; the
  union of B, 4 and 5 is equivalent to \KBfour; the other eleven are equivalent to \Sfive{}
  (\texttt{KT\_iff\_KT\_union\_KD}, \texttt{KDTB\_iff\_KTB}, \ldots,
  \texttt{KDTB45\_iff\_S5}).
\end{enumerate}
\end{theorem}
\begin{proof}
(1) By Corollary~\ref{cor:cube} the two presentations of each pair are sound and complete
for the same class of frames. In particular, all instances of B and of 4 are theorems of
\Sfive; no Hilbert derivation of them is given.
(2) Two presentations are equivalent if every member of each is a theorem of the other,
by Lemma~\ref{lem:mono}(2) (in two-sided form \texttt{iff\_of\_axioms}). Four of the equivalences, those of
the union of D and T and of its unions with one of B, 4 and 5, need only that D is a
theorem of \KT{} (Example~\ref{ex:ktd}). The others use (1); the three unions that contain
D and B but not T, namely those of D, B and 4, of D, B and 5, and of D, B, 4 and 5, use in
addition that T is a theorem of the union of D, B and 4 (\texttt{T\_thm\_DB4}): from $\varphi\supset\Box\Diamond\varphi$ (B),
$\Box\Diamond\varphi\supset\Diamond\Diamond\varphi$ (D) and
$\Diamond\Diamond\varphi\supset\Diamond\varphi$ (4) one obtains
$\varphi\supset\Diamond\varphi$, and T follows by contraposition at $\neg\varphi$ and double
negation. The formula $\Diamond\Diamond\varphi\supset\Diamond\varphi$ used here follows from 4 at
$\neg\varphi$ by contraposition and double negation.
\end{proof}

The strict inclusions are stated for formulas over a type of atoms with one element
(\texttt{ProperSublogic}). The atom $p$ at which the countermodels refute a schema then
exists without an assumption on the type of atoms.

\begin{theorem}[Strict inclusions]
\label{thm:strict}
Over a type of atoms with one element, the following hold.
\begin{enumerate}
\item $Ax_1<Ax_2$ for each of the $26$ edges of Fig.~\ref{fig:cube}, where $Ax_1$ is the
  lower and $Ax_2$ the upper presentation (\texttt{K\_lt\_KD}, \texttt{KD\_lt\_KT},
  \ldots, \texttt{KD45\_lt\_S5}); for the three edges from \Sfour, \KTB{} and \KBfour{} to
  \Sfive, $Ax_2$ is the presentation \KTBfour{} (\texttt{S4\_lt\_KTB4},
  \texttt{KTB\_lt\_KTB4}, \texttt{KB4\_lt\_KTB4}).
\item Neither of \Sfour{} and \KTB, and neither of \Sfour{} and \KBfour, is included in the
  other (\texttt{S4\_KTB\_incomparable}, \texttt{S4\_KB4\_incomparable}).
\end{enumerate}
\end{theorem}
\begin{proof}
\emph{Inclusions.} For $21$ edges the lower presentation is a subset of the upper one, and
Lemma~\ref{lem:mono}(1) applies; the three edges from \Sfour, \KTB{} and \KBfour{} to
\Sfive{} are proved for the presentation \KTBfour. For the edges $\KD<\KT$, $\KDB<\KTB$,
$\KDfour<\Sfour$ and $\Kfourfive<\KBfour$, every member of the lower presentation is a
theorem of the upper one, by Example~\ref{ex:ktd} and Theorem~\ref{thm:presentations}(1),
and Lemma~\ref{lem:mono}(2) applies (the \Isa{} proof of $\Kfourfive\le\KBfour$ is
semantic instead, by inclusion of the classes of frames). The inclusion $\KDfourfive\le\Sfive$ is proved
semantically: every equivalence frame is serial within the universe, transitive and
Euclidean, so the claim follows from soundness of \KDfourfive{} and completeness of
\Sfive{} (\texttt{S5\_of\_KD45}).

\emph{Non-inclusions.} For each edge a theorem of the upper presentation is refuted, by
Corollary~\ref{cor:nonderiv}, on a finite frame of the class of the lower one. For $25$
edges this theorem is an instance of a schema of the upper presentation at an atom; for
instance, for $\KD<\KT$ and $\KDfour<\Sfour$, T at $p$ is refuted on a frame of
\KDfourfive{} (Example~\ref{ex:counter}). For
$\KDfourfive<\Sfive$ it is the instance of B at $p$, which is a theorem of \Sfive{} by
Theorem~\ref{thm:presentations}(1). Part~(2) is proved in the same way: B fails on a
reflexive transitive frame with three worlds, of which the first is related to the other
two; 4 fails on a reflexive symmetric frame with three worlds $w_1$, $w_2$, $w_3$ in which
$w_1$ and $w_3$ are related to $w_2$ and not to each other; and T fails on the frame with one world
and the empty relation, which is symmetric and transitive.
\end{proof}

The two theorems settle the edges. Theorem~\ref{thm:order} determines the whole order,
with the $51$ pairs of incomparable logics and hence $102$ non-inclusions between
incomparable logics.

\begin{definition}[Signature]
\label{def:sig}
Let the type of atoms have one element $p$, and let $L$ be the presentation that is named
first at a node of Fig.~\ref{fig:cube}. The \emph{signature} $\mathrm{sig}(L)$ of $L$ is
the set of those of D, T, B, 4 and 5 whose instance at $p$ is a theorem of $L$.
\end{definition}

For example $\mathrm{sig}(\KT)=\{\mathrm{D},\mathrm{T}\}$
and $\mathrm{sig}(\KBfour)=\{\mathrm{B},4,5\}$.

\begin{theorem}[The order of the cube]
\label{thm:order}
Over a type of atoms with one element, $L_1\le L_2$ if and only if
$\mathrm{sig}(L_1)\subseteq\mathrm{sig}(L_2)$, for any two of the fifteen logics
(\texttt{cube\_order}). In particular:
\begin{enumerate}
\item the fifteen logics are distinct (\texttt{cube\_distinct});
\item the covering pairs of the order are the $26$ edges of Fig.~\ref{fig:cube}
  (\texttt{cube\_edges}, \texttt{cube\_edges\_fig});
\item of the $225$ ordered pairs, $102$ are pairs of incomparable logics
  (\texttt{cube\_noninclusions});
\item for each such pair, some theorem of the first logic is not a theorem of the second
  (\texttt{not\_included}).
\end{enumerate}
\end{theorem}
\begin{proof}
The signatures are established first, by $75$ facts: every schema in $\mathrm{sig}(L)$ has all its
instances as theorems of $L$ (\texttt{sig\_sound}), and for every schema not in $\mathrm{sig}(L)$
the instance at $p$ is not a theorem of $L$ (\texttt{sig\_complete}). The $31$ positive facts
are axioms of the presentation, except for D in \KT, \KTB, \Sfour{} and \Sfive{}
(Example~\ref{ex:ktd}), B and 4 in \Sfive{} and 5 in \KBfour{}
(Theorem~\ref{thm:presentations}(1)). The $44$ negative facts are refuted on finite frames,
by Corollary~\ref{cor:nonderiv}. If $L_1\le L_2$, the instance at $p$ of every schema in
$\mathrm{sig}(L_1)$ is a theorem of $L_2$, hence the schema is in $\mathrm{sig}(L_2)$. Conversely, every
axiom of $L_1$ is an instance of a schema in $\mathrm{sig}(L_1)\subseteq\mathrm{sig}(L_2)$, hence a
theorem of $L_2$, and Lemma~\ref{lem:mono}(2) applies. The statements about the edges and
the pairs are then about fifteen subsets of a five-element set; they are decided by
evaluation, with \texttt{decide} in \Lean{} and with \texttt{code\_simp} or \texttt{simp}
in \Isa.
\end{proof}

Completeness (Corollary~\ref{cor:cube}) yields theorems for which no derivation in the
calculus is given. Each of the test formulas F1 to F10 of~\cite[Sect.~8]{CADE2025} is shown to be a
theorem of a logic of the cube by proving it valid on the frames of that logic; for
example F2, $\Diamond\Box\varphi\supset\Box\Diamond\varphi$, is a theorem of \KB{} and of
\Kfive, which are incomparable.

\subsection{Five further logics}
\label{sec:extensions}

\begin{table}[t]
\centering
\caption{Five further schemata and their frame conditions. In the conditions, $x$, $y$,
$z$ and $u$ range over the admitted worlds of a frame $(W,R)$. The names are those of the
\Lean{} formalisation.}
\label{tab:extschemata}
\footnotesize
\begin{tabular}{@{}llp{4.8cm}l@{}}
\toprule
Schema & Instances & Frame condition & Names \\
\midrule
G & $\Diamond\Box\varphi\supset\Box\Diamond\varphi$ &
  confluent:\newline $R\,x\,y\wedge R\,x\,z\rightarrow\exists u.\ R\,y\,u\wedge R\,z\,u$ &
  \texttt{Schema.G}, \texttt{ConfluentOn} \\
Alt1 & $\Diamond\varphi\supset\Box\varphi$ &
  functional:\newline $R\,x\,y\wedge R\,x\,z\rightarrow y=z$ &
  \texttt{Schema.Alt1}, \texttt{FunctionalOn} \\
.3 & $\Box(\Box\varphi\supset\psi)\vee\Box(\Box\psi\supset\varphi)$ &
  weakly connected:\newline $R\,x\,y\wedge R\,x\,z\rightarrow R\,y\,z\vee R\,z\,y$ &
  \texttt{Schema.Dot3}, \texttt{WeaklyConnectedOn} \\
Dense & $\Box\Box\varphi\supset\Box\varphi$ &
  dense:\newline $R\,x\,z\rightarrow\exists y.\ R\,x\,y\wedge R\,y\,z$ &
  \texttt{Schema.Dense}, \texttt{DenseOn} \\
Tr & $\varphi\supset\Box\varphi$ &
  trivial:\newline $R\,x\,y\rightarrow x=y$ &
  \texttt{Schema.Tr}, \texttt{TrivialOn} \\
\bottomrule
\end{tabular}
\end{table}

\begin{definition}[Five logics beyond the cube]
\label{def:five}
With the schemata of Table~\ref{tab:extschemata}, let
\begin{gather*}
\mathbf{S4.2} := \Sfour\cup\mathrm{G}, \qquad
\mathbf{S4.3} := \Sfour\cup\mathrm{.3}, \qquad
\mathbf{KD!} := \KD\cup\mathrm{Alt1}, \\
\mathbf{KDe} := \mathrm{Dense}, \qquad
\mathbf{Triv} := \KT\cup\mathrm{Tr}.
\end{gather*}
The class of frames of each of these presentations is given by the conditions of its
schemata: reflexive, transitive and confluent for $\mathbf{S4.2}$; reflexive, transitive
and weakly connected for $\mathbf{S4.3}$; serial within the universe and functional for
$\mathbf{KD!}$; dense for $\mathbf{KDe}$; reflexive and trivial for $\mathbf{Triv}$.
\end{definition}

The names $\mathbf{S4.2}$ and $\mathbf{S4.3}$ are customary; Lemmon and Scott~\cite{LemmonScott77} attribute them to Dummett and Lemmon. $\mathbf{Triv}$ is
the trivial logic. $\mathbf{KD!}$ and $\mathbf{KDe}$ are our names for \KD{} with Alt1
and for \K{} with Dense. All five conditions of
Table~\ref{tab:extschemata} are relativised to the universe. Confluence and density
assert the existence of a related world, which has to be admitted, as for seriality
(Remark~\ref{rem:relativisation}). The three universal conditions are stated in the
relativised form as well; only the admitted worlds matter for truth at an admitted world
(Remark~\ref{rem:universe}).

\begin{remark}[Weak connectedness]
\label{rem:dot3}
Weak connectedness is often stated with a third disjunct, $R\,y\,z\vee y=z\vee R\,z\,y$.
That condition is not sufficient for the schema .3 in the form of
Table~\ref{tab:extschemata}: on a frame with a single edge $w_1\to w_2$ it holds, and the
instance $\Box(\Box p\supset p)\vee\Box(\Box p\supset p)$ of .3 is false at $w_1$
(\texttt{Dot3\_not\_sound\_weaklyConnectedTextbookOn}). The condition without the disjunct
makes every admitted successor of an admitted world reflexive. Over reflexive frames the two
conditions coincide. Lemmon and Scott~\cite[pp.~69--70]{LemmonScott77} distinguish the two
conditions, for two related schemata, and note that they coincide over reflexive relations.
The schema .3 in the form of Table~\ref{tab:extschemata} is a variant, going back to an
observation of Geach, of the schema $\Box(\Box\varphi\supset\Box\psi)\vee
\Box(\Box\psi\supset\Box\varphi)$ of Dummett and Lemmon~\cite[p.~69]{LemmonScott77}.
\end{remark}

\begin{proposition}[Canonical frames]
\label{prop:extcanon}
Let $Ax$ be a presentation.
\begin{enumerate}
\item Let $\ACC$ be a saturated abstract consistency class for $Ax$. The canonical
  relation of $\ACC$ is functional if $Ax$ contains all instances of Alt1, weakly connected
  if it contains all instances of .3, and trivial if it contains all instances of Tr
  (\texttt{canonR\_functional}, \texttt{canonR\_weaklyConnected},
  \texttt{canonR\_trivial}).
\item The canonical frame of $Ax$ is confluent if $Ax$ contains all instances of G, and
  dense if it contains all instances of Dense (\texttt{canonR\_confluent},
  \texttt{canonR\_dense}).
\end{enumerate}
\end{proposition}
\begin{proof}
(1) follows from Lemma~\ref{lem:maximal}. For functionality: if $\varphi$ belongs to one
successor of $H$, then $\Diamond\varphi\in H$, hence $\Box\varphi\in H$ by Alt1, and
$\varphi$ belongs to every successor.
(2) Unlike the conditions considered so far, confluence and density are not proved for an
arbitrary abstract consistency class. Both proofs show that a certain set is consistent
in the Hilbert calculus, with the rules of Lemma~\ref{lem:local}; for density, two auxiliary
theorems of \K{} are obtained from the completeness of \K{} (\texttt{thm\_of\_valid}). For confluence, let
$H_1$ and $H_2$ be successors of $H$; we show that $H_1^{\Box}\cup H_2^{\Box}$ is
consistent, so that a maximal consistent set that includes it is a common successor. In
outline: if the union were inconsistent, there would be a formula $\theta$ that is a local
consequence of members of $H_1^{\Box}$ and whose negation is a local consequence of
members of $H_2^{\Box}$. By Lemma~\ref{lem:local}(3), $\Box\theta\in H_1$ and
$\Box\neg\theta\in H_2$. Then $\Diamond\Box\theta\in H$, hence $\Box\Diamond\theta\in H$
by G, and $\Diamond\theta\in H_2$, which contradicts $\Box\neg\theta\in H_2$. For density,
let $H'$ be a successor of $H$; the set $H^{\Box}\cup\{\Diamond\chi\mid\chi\in H'\}$ is
consistent, and a maximal consistent set that includes it is a successor of $H$ and has $H'$ as a
successor.
\end{proof}

\begin{theorem}[\texttt{S4\_2\_iff}, \texttt{KDAlt1\_iff}, \texttt{S4\_3\_iff}, \texttt{KDe\_iff},
  \texttt{Triv\_iff}]
\label{thm:five}
Each of the five presentations of Definition~\ref{def:five} is sound and complete for its
class of frames, and its canonical frame belongs to that class. Theorem~\ref{thm:strong},
in its version for classes of frames, and Theorem~\ref{thm:shallow} therefore apply to each
of them.
\end{theorem}
\begin{proof}
Soundness holds by Theorem~\ref{thm:soundness}, since each schema of
Table~\ref{tab:extschemata} is valid on the frames that satisfy its condition. Completeness
holds by Theorem~\ref{thm:completeness}, since the canonical frame of each presentation
belongs to its class, by Propositions~\ref{prop:canonframe} and~\ref{prop:extcanon}.
\end{proof}

\begin{proposition}[Inclusions]
\label{prop:fiveincl}
\[ \Sfour<\mathbf{S4.2}<\mathbf{S4.3}<\Sfive<\mathbf{Triv}, \qquad
   \K<\mathbf{KDe}<\KT, \qquad \KD<\mathbf{KD!} , \]
and $\mathbf{KD!}$ and \KT{} are incomparable. The strict inclusions hold over a type of
atoms with one element.
\end{proposition}
\begin{proof}
The inclusions $\mathbf{S4.2}\le\mathbf{S4.3}\le\Sfive$ are proved semantically, by
inclusion of the classes of frames; the inclusions $\Sfive\le\mathbf{Triv}$ and
$\mathbf{KDe}\le\KT$ hold because the instances of 5 are instances of Tr and the instances
of Dense are instances of T; the others hold by inclusion of the
presentations. The non-inclusions are witnessed on finite frames
(Corollary~\ref{cor:nonderiv}). The formal statements are \texttt{S4\_lt\_S4\_2},
\texttt{S4\_2\_lt\_S4\_3}, \texttt{S4\_3\_lt\_S5}, \texttt{S5\_lt\_Triv},
\texttt{K\_lt\_KDe}, \texttt{KDe\_lt\_KT}, \texttt{KD\_lt\_KDAlt1} and
\texttt{KDAlt1\_KT\_incomparable}.
\end{proof}

The witness for $\mathbf{S4.2}<\mathbf{S4.3}$ is an instance of .3 in one atom. The
instance of .3 with $\varphi=\psi=p$ is a theorem of \Sfour, but the instance with
$\varphi=\Box(p\supset\Box p)$ and $\psi=p\vee\Diamond(p\wedge\Diamond\neg p)$ is
refuted at the root of a confluent reflexive transitive frame with five worlds
(\texttt{Dot3\_not\_in\_S4\_2}). With this witness, all strict inclusions of this paper
are stated over a type of atoms with one element. A strict inclusion over such a type carries
over to every non-empty type of atoms, by renaming atoms; this is not formalised.

\section{Cut-free tableau calculi}
\label{sec:tableau}

Theorem~\ref{thm:modelexistence} does not refer to a calculus. In this section it is
applied, as an example, to calculi of a second kind: tableau calculi without signs and
without a cut rule, for \K, \KT, \Kfour{} and \Sfour. Other calculi can be added in the same
way; what has to be shown for each is that it is sound and that its consistent sets form
an abstract consistency class whose canonical frame belongs to the intended class.

\begin{definition}[Closed branches; \texttt{Closed}]
\label{def:closed}
A \emph{branch} is a list $\Gamma$ of formulas. For a list $\Gamma$ let $\Gamma^{\Box}$ be
the list of the formulas $\varphi$ with $\Box\varphi$ in $\Gamma$ (\texttt{unbox}). Let
$u_{\mathrm{T}}$ and $u_4$ be truth values. The predicate ``$\Gamma$ \emph{closes}'' is defined
inductively by the rules of Fig.~\ref{fig:tableau}, where the rule (T) is present if $u_{\mathrm{T}}$
is true and the rule (4) is present if $u_4$ is true. The four choices of $u_{\mathrm{T}}$ and $u_4$
give the calculi for \K{} (neither rule), \KT{} (T), \Kfour{} (4) and \Sfour{} (both).
\end{definition}

\begin{figure}[t]
\small
\[
\text{(ax)}\ \frac{\varphi\in\Gamma\qquad\neg\varphi\in\Gamma}{\Gamma\cl}
\qquad
(\neg\neg)\ \frac{\neg\neg\varphi\in\Gamma\qquad \varphi,\Gamma\cl}{\Gamma\cl}
\qquad
(\neg\supset)\ \frac{\neg(\varphi\supset\psi)\in\Gamma\qquad \neg\psi,\varphi,\Gamma\cl}{\Gamma\cl}
\]
\[
(\supset)\ \frac{\varphi\supset\psi\in\Gamma\qquad \neg\varphi,\Gamma\cl\qquad \psi,\Gamma\cl}{\Gamma\cl}
\qquad
(\Box)\ \frac{\neg\Box\varphi\in\Gamma\qquad \neg\varphi,\Gamma^{\Box}\cl}{\Gamma\cl}
\]
\[
\text{(T)}\ \frac{\Box\varphi\in\Gamma\qquad \varphi,\Gamma\cl}{\Gamma\cl}
\qquad\qquad
\text{(4)}\ \frac{\Box\varphi\in\Gamma\qquad \Box\Box\varphi,\Gamma\cl}{\Gamma\cl}
\]
\caption{The rules for closed branches. ``$\varphi,\Gamma$'' is the list $\Gamma$ extended
by $\varphi$.}
\label{fig:tableau}
\end{figure}

Read from the conclusion upwards, a rule is a step of a tableau. To close the branch
$\Gamma$, one picks a formula of $\Gamma$, adds what the rule prescribes, and closes the
resulting branch, or for $(\supset)$ both resulting branches. A branch closes by (ax) when it
contains a formula and its negation. The rules are \emph{unsigned}: a formula is not
marked as true or false, and falsity of $\varphi$ is expressed by $\neg\varphi$. The rules
cover every form of formula over the primitive connectives of Definition~\ref{def:fm}; the
connectives $\vee$, $\wedge$ and $\Diamond$ are abbreviations and need no rules. Atoms and
negated atoms are not decomposed; they are used by (ax). The forms $\neg\neg\varphi$,
$\varphi\supset\psi$, $\neg(\varphi\supset\psi)$ and $\neg\Box\varphi$ each have one rule. A
formula $\Box\varphi$ has no rule of its own in \K: it is used by $(\Box)$, which carries
$\varphi$ to the successor world; it is used also by (T) in \KT, by (4) in \Kfour, and by
both in \Sfour. The
propositional rules keep all formulas of the branch. The modal rule $(\Box)$ passes to a
successor world at which $\varphi$ is false: the new branch keeps only $\neg\varphi$ and the
formulas $\chi$ with $\Box\chi$ in $\Gamma$. A formula $\varphi$ is proved by closing the
branch $[\neg\varphi]$ (Corollary~\ref{cor:tabhilbert}).

\begin{example}
\label{ex:tableau}
The branch $[\neg(\Box(p\supset q)\supset(\Box p\supset\Box q))]$ closes in the calculus
for \K{} (\texttt{closed\_K\_axiom}). Two applications of $(\neg\supset)$
add $\Box(p\supset q)$, $\neg(\Box p\supset\Box q)$, $\Box p$ and $\neg\Box q$. The rule
$(\Box)$ for $\neg\Box q$ yields the branch $[\neg q,\ p,\ p\supset q]$. The rule $(\supset)$
for $p\supset q$ splits it into a branch with $\neg p$, which closes by (ax) with $p$, and a
branch with $q$, which closes by (ax) with $\neg q$. In both formalisations the theorem
\texttt{closed\_K\_axiom} is obtained from the axiom K of the Hilbert calculus by
Corollary~\ref{cor:tabhilbert}, and not by constructing this tableau.
\end{example}

\begin{remark}
\label{rem:tableau}
The first five rules are the tableau rules for \K{}~\cite{Fitting1983,Gore99}, in the
unsigned form of~\cite{Gore99}, and (T) is Fitting's rule for reflexivity~\cite{Fitting1983}. The rule (4) is not
the usual one. The standard calculi for \Kfour{} and \Sfour{} build transitivity into the
modal rule, which then keeps the boxed formulas of the branch~\cite[Fig.~6]{Gore99}. We use (4) because it leaves the modal rule, and with it condition
(\texttt{box}) of Definition~\ref{def:acc}, unchanged. The rule introduces the formula
$\Box\Box\varphi$, which is in general not a subformula of a formula of the branch. The
calculi for \Kfour{} and \Sfour{} are therefore cut-free but do not have the subformula
property; this observation is not formalised. We make no claim about termination of proof search. The other logics of the
cube are not treated here.
\end{remark}

A world $w$ of a model $M$ \emph{satisfies} a formula $\varphi$ if $M,w\models\varphi$.

\begin{lemma}[\texttt{Closed.mono}, \texttt{Closed.sound}]
\label{lem:tabsound}
Let $u_{\mathrm{T}}$ and $u_4$ be fixed.
\begin{enumerate}
\item If $\Gamma$ closes and every member of $\Gamma$ is a member of $\Gamma'$, then
  $\Gamma'$ closes.
\item Let $\Gamma$ close, and let $R$ be reflexive if $u_{\mathrm{T}}$ is true and transitive if $u_4$
  is true. Then no admitted world of a model $\langle W,R,V\rangle$ satisfies all members
  of $\Gamma$.
\end{enumerate}
\end{lemma}

\begin{definition}[Tableau consistency; \texttt{TabConsistent}]
\label{def:tabcons}
A set of formulas is \emph{tableau consistent} if no list of members of it closes.
\end{definition}

\begin{theorem}[\texttt{tab\_acc}$_0$, \texttt{tab\_boxT}, \texttt{tab\_box4}]
\label{thm:tabacc}
For all $u_{\mathrm{T}}$ and $u_4$, the tableau-consistent sets form an abstract consistency class
$\ACC$ for the empty presentation. If $u_{\mathrm{T}}$ is true, then $\Box\varphi\in S\in\ACC$ implies
$S\cup\{\varphi\}\in\ACC$ (\texttt{BoxT}); if $u_4$ is true, then $\Box\varphi\in S\in\ACC$
implies $S\cup\{\Box\Box\varphi\}\in\ACC$ (\texttt{Box4}).
\end{theorem}
\begin{proof}
Closure under subsets and finite character hold by Definition~\ref{def:tabcons}, and
(\texttt{ax}) holds vacuously. Condition (\texttt{atom}) follows from rule (ax). Each of
the conditions (\texttt{negneg}), (\texttt{imp}), (\texttt{negimp}) and (\texttt{box})
follows from the rule $(\neg\neg)$, $(\supset)$, $(\neg\supset)$ and $(\Box)$, respectively,
and Lemma~\ref{lem:tabsound}(1); so do \texttt{BoxT} and \texttt{Box4} from (T) and (4).
\end{proof}

The class is one for the empty presentation because the tableau calculi have no axioms.
The rules (T) and (4) enter through the conditions \texttt{BoxT} and \texttt{Box4}, which
are stated outside the class.

\begin{lemma}[\texttt{canonR\_reflexive\_of\_boxT}, \texttt{canonR\_transitive\_of\_box4}]
\label{lem:boxT4}
Let $\ACC$ be a collection of sets of formulas, with its maximal members and its canonical
relation as in Definitions~\ref{def:maximal} and~\ref{def:canonical}. If
$\Box\varphi\in S\in\ACC$ implies $S\cup\{\varphi\}\in\ACC$, the canonical relation of
$\ACC$ is reflexive. If $\Box\varphi\in S\in\ACC$ implies
$S\cup\{\Box\Box\varphi\}\in\ACC$, it is transitive.
\end{lemma}

The lemma uses none of the conditions of Definition~\ref{def:acc}; in particular it applies
to abstract consistency classes that are not saturated.

\begin{theorem}[Completeness of the tableau calculi; \texttt{complete\_list}]
\label{thm:tabcomplete}
Let $\Gamma$ be a list of formulas. Suppose that in every model whose relation is
reflexive if $u_{\mathrm{T}}$ is true and transitive if $u_4$ is true, no admitted world satisfies all
members of $\Gamma$. Then $\Gamma$ closes.
\end{theorem}
\begin{proof}
If $\Gamma$ does not close, then the set of its members is tableau consistent, by
Lemma~\ref{lem:tabsound}(1). By Theorems~\ref{thm:tabacc} and~\ref{thm:modelexistence} it
is satisfied at an admitted world of the canonical model, whose relation is reflexive or
transitive as required, by Lemma~\ref{lem:boxT4}.
\end{proof}

As for Theorem~\ref{thm:completeness}, the models of the hypothesis range over all types of
worlds of one universe level in \Lean{} and over the type of worlds of the canonical model
of the tableau-consistent sets in \Isa{} (Remark~\ref{rem:worldtype}).

\begin{corollary}[\texttt{tab\_iff\_hilbert\_K}, \ldots, \texttt{tab\_iff\_hilbert\_S4}]
\label{cor:tabhilbert}
For each of \K, \KT, \Kfour{} and \Sfour, the branch $[\neg\varphi]$ closes in the tableau
calculus of the logic if and only if $\varphi$ is a theorem of its Hilbert calculus.
\end{corollary}
\begin{proof}
By Lemma~\ref{lem:tabsound}(2), Theorem~\ref{thm:tabcomplete} and
Corollary~\ref{cor:cube}.
\end{proof}

\begin{corollary}[Admissibility of cut; \texttt{cut\_admissible}]
\label{cor:cut}
The cut rule
\[
\text{(cut)}\ \frac{\varphi,\Gamma\cl\qquad \neg\varphi,\Gamma\cl}{\Gamma\cl}
\]
is admissible: if $\varphi,\Gamma$ and $\neg\varphi,\Gamma$ close, then $\Gamma$ closes.
\end{corollary}
\begin{proof}
Consider a model whose relation is reflexive if $u_{\mathrm{T}}$ is true and transitive if $u_4$ is
true, and an admitted world $w$ of it. By Lemma~\ref{lem:tabsound}(2), $w$ does not satisfy
all members of $\varphi,\Gamma$, nor all members of $\neg\varphi,\Gamma$. Since $w$
satisfies $\varphi$ or $\neg\varphi$, it does not satisfy all members of $\Gamma$. Hence
$\Gamma$ closes, by Theorem~\ref{thm:tabcomplete}.
\end{proof}

The calculi have no cut rule, and the corollary shows that adding it would not change
which branches close. By Corollary~\ref{cor:cut} and Lemma~\ref{lem:tabsound}(1), the class
of tableau-consistent sets is saturated (\texttt{tab\_acc}). Saturation is thus a
consequence of completeness. It could not have been assumed in the proof of completeness,
because for this class it is equivalent to the admissibility of cut (the direction from
cut to saturation is \texttt{tab\_acc}; the converse is not formalised). Obtaining cut-free
completeness and the admissibility of cut from a model existence theorem without
saturation is the classical application of the method~\cite{Smullyan1968,Andrews71,Fitting1983}; see also~\cite[Remark~6.15]{BKK2004} and~\cite{FromSchlichtkrull25}.

The proof of Corollary~\ref{cor:cut} is semantic. It shows, through completeness, that a
closed tableau without cut exists, but it does not construct one from a closed tableau with
cuts. Such a construction, \emph{syntactic cut elimination}, is a different result and is
not proved here; for a sequent calculus for \GL{} it is formalised in Coq by Gor\'e, Ramanayake and Shillito~\cite{GoreRamanayakeShillito21}.

\section{Further metatheory}
\label{sec:meta}

This section collects results beyond soundness and completeness (RQ3). Two of them need
other models than the canonical one: \GL, whose canonical frame does not belong to its
class of frames, is complete for a finite
model built from maximal consistent sets (Sect.~\ref{sec:gl}), and the finite model
property of the cube is obtained by filtration (Sect.~\ref{sec:fmp}). The others are
uniform substitution, bisimulation and compactness.

\subsection{G\"odel--L\"ob logic}
\label{sec:gl}

\begin{definition}[\GL; {\cite{Boolos1994}}]
\label{def:gl}
\emph{L\"ob's schema} is $\Box(\Box\varphi\supset\varphi)\supset\Box\varphi$. The
presentation \GL{} is the union of the schema 4 and L\"ob's schema. A relation $R$ is
\emph{conversely well-founded} if its converse is well-founded, that is, if every property
that holds at a world whenever it holds at all its $R$-successors holds at all worlds. The
class of \GL{} consists of the transitive, conversely well-founded relations.
\end{definition}

Classically, a relation $R$ is conversely well-founded if and only if there is no infinite
sequence $x_0,x_1,\ldots$ with $R\,x_i\,x_{i+1}$ for all $i$; this equivalence is not
formalised.

\GL{} is sound for its class, by well-founded induction along the relation
(\texttt{Loeb\_sound}). It is not \emph{canonical}~\cite[Def.~4.30]{BlackburnDeRijkeVenema2001}: the
canonical relation of \GL{} is not
conversely well-founded~\cite{Boolos1994} (not formalised), so Theorem~\ref{thm:completeness} does not
apply. Completeness is proved with a finite model, as in~\cite{Segerberg71,Boolos1994}.

\begin{definition}[Trace model]
\label{def:trace}
Let $\varphi$ be a formula and $S$ the list of its subformulas, in which every subformula
occurs once (\texttt{nodup\_subformulas}). The
\emph{trace} of a set $H$ of formulas is $\{\chi\in S\mid\chi\in H\}$. The worlds of the \emph{trace model} are the traces of
the maximal \GL-consistent sets. A trace $t$ is related to a trace $t'$ if
\begin{enumerate}
\item for every $\Box\theta$ in $S$ with $\Box\theta\in t$, both $\theta\in t'$ and
  $\Box\theta\in t'$, and
\item there is a $\Box\theta$ in $S$ with $\Box\theta\in t'$ and $\Box\theta\notin t$.
\end{enumerate}
An atom is true at a trace if it belongs to it.
\end{definition}

Condition~(1) carries the boxed formulas of a trace along the relation, and with it the
relation is transitive. Condition~(2) makes it strict: along the relation, the number of
boxed formulas of $S$ in a trace increases.

\begin{theorem}[\texttt{GL\_iff}, \texttt{GL\_valid}, \texttt{GL\_fmp}]
\label{thm:gl}
A formula $\varphi$ is a theorem of \GL{} if and only if it is valid on the transitive,
conversely well-founded relations. It is a theorem of \GL{} if and only if it is true at
every admitted world of every model over such a relation that has at most $2^{n}$ admitted
worlds, where $n$ is the number of distinct subformulas of $\varphi$.
\end{theorem}
\begin{proof}
Let $\varphi$ not be a theorem of \GL. Then $\{\neg\varphi\}$ is consistent and is
contained in a maximal consistent set $H_0$ (Lemma~\ref{lem:lindenbaum}). The trace model
refutes $\varphi$ at the trace of $H_0$, and it has at most $2^{n}$ worlds, since every
trace is a subset of $S$. Its relation is transitive, and it is conversely well-founded
because the number of boxed formulas in a trace increases strictly along it
(\texttt{boxCount\_lt}, \texttt{glR\_converseWellFounded}).

That $\varphi$ is false at the trace of $H_0$ follows from a truth lemma for the trace
model, in the form of Theorem~\ref{thm:truth}: for a maximal consistent set $H$ and a
formula $\chi$ of $S$, if $\chi\in H$ then $\chi$ is true at the trace of $H$, and if
$\neg\chi\in H$ then $\chi$ is false there (\texttt{gl\_truth\_lemma}). Its main
case is a maximal consistent set $H$ and a formula $\Box\psi$ of $S$ with $\Box\psi\notin H$.
One shows that the set
$\{\theta,\Box\theta\mid\Box\theta\in H\}\cup\{\Box\psi,\neg\psi\}$ is consistent; a maximal
consistent set that includes it has a trace related to that of $H$ at which $\psi$ is
false. If the set were inconsistent, Lemma~\ref{lem:local}(3) would give
$\Box(\Box\psi\supset\psi)\in H$, and L\"ob's schema would give $\Box\psi\in H$.
\end{proof}

The second equivalence of Theorem~\ref{thm:gl} is formalised as its two directions
(\texttt{GL\_valid}, \texttt{GL\_fmp}).
The maximal consistent sets are provided by Lemma~\ref{lem:lindenbaum} and
Theorem~\ref{thm:consistentacc}; the worlds, which are traces, and the relation of
Definition~\ref{def:trace} differ from those of the canonical model. Both formalisations also prove $\Kfour<\GL$, the incomparability of
\GL{} and \Sfour, and that $\neg\Box\bot_a$ is not a theorem of \GL{}
(\texttt{K4\_lt\_GL}, \texttt{GL\_S4\_incomparable}, \texttt{Con\_not\_in\_GL}). The
countermodels are the two frames with one world: with the empty relation, which is a frame
of \GL, and with the reflexive relation, which is a frame of \Kfour{} and of \Sfour.

\subsection{The finite model property}
\label{sec:fmp}

For the logics of the cube, finite models are obtained by filtration~\cite[Sect.~2.3]{BlackburnDeRijkeVenema2001}. A filtration merges the worlds of a model that
agree on a finite set of formulas, and keeps enough of the relation that these formulas
keep their truth values. In this subsection $S$ is a list of formulas
that is closed under subformulas. The list of subformulas of a formula
contains each subformula once, however often it occurs (\texttt{nodup\_subformulas}), so that
its length is the number of distinct subformulas; for
$a\supset a$ it is $[a\supset a,\ a]$. It is closed under subformulas
(\texttt{subClosed\_subformulas}).

\begin{definition}[Filtration; cf.\ {\cite[Sect.~2.3]{BlackburnDeRijkeVenema2001}};
  \texttt{IsFiltration}]
\label{def:filtration}
Let $M=\langle W,R,V\rangle$ be a model. The \emph{$S$-theory} of a world $w$ is the set
$\mathrm{th}(w)$ of the members of $S$ that are true at $w$. The \emph{filtered worlds} are
the $S$-theories of the admitted worlds of $M$. A relation $R^{f}$ on the filtered worlds
is a \emph{filtration} of $M$ through $S$ if
\begin{enumerate}
\item $R\,w\,v$ implies $\mathrm{th}(w)\mathrel{R^{f}}\mathrm{th}(v)$, for all admitted
  $w$ and $v$, and
\item $T\mathrel{R^{f}}T'$ and $\Box\chi\in T$ imply $\chi\in T'$, for every $\Box\chi$ in
  $S$.
\end{enumerate}
The \emph{filtered model} has the filtered worlds as its worlds, the relation $R^{f}$, and
the valuation that makes an atom true at a theory that contains it.
\end{definition}

Unlike in~\cite[Def.~2.36]{BlackburnDeRijkeVenema2001}, no quotient of the set of worlds is formed: the
filtered worlds are the theories themselves, and two of them are equal if and only if they
contain the same formulas.

\begin{lemma}[Filtration lemma; \texttt{filtration\_lemma}, \texttt{fworld\_finite}]
\label{lem:filtration}
Let $R^{f}$ be a filtration of $M$ through $S$. For every $\chi$ in $S$ and every admitted
world $w$ of $M$, $\chi$ is true at $w$ in $M$ if and only if it is true at
$\mathrm{th}(w)$ in the filtered model. There are at most $2^{|S|}$ filtered worlds.
\end{lemma}

\begin{definition}[Three filtrations; \texttt{smallest}, \texttt{lemmon}, \texttt{eqv}]
\label{def:threefiltrations}
For filtered worlds $T$ and $T'$:
\begin{enumerate}
\item the \emph{smallest filtration} relates $T$ to $T'$ if there are admitted worlds $w$
  and $v$ with $T=\mathrm{th}(w)$, $T'=\mathrm{th}(v)$ and $R\,w\,v$;
\item \emph{Lemmon's filtration} relates $T$ to $T'$ if $\Box\chi\in T$ implies $\chi\in T'$
  and $\Box\chi\in T'$, for every $\Box\chi$ in $S$;
\item the \emph{equivalence filtration} relates $T$ to $T'$ if $T$ and $T'$ contain the
  same formulas $\Box\chi$ of $S$.
\end{enumerate}
\end{definition}

The smallest filtration is that of~\cite[Sect.~2.3]{BlackburnDeRijkeVenema2001}; in the
terminology of Chellas~\cite[Sect.~3.5]{ddl:C80} it is the finest one. The relation of~(2),
commonly named after Lemmon, is the transitive filtration
of~\cite[Lemma~2.42]{BlackburnDeRijkeVenema2001} and~\cite[Thm.~3.20(2)]{ddl:C80}. The name
\emph{equivalence filtration} is ours.

\begin{lemma}[\texttt{isFiltration\_smallest}, \texttt{isFiltration\_lemmon},
  \texttt{isFiltration\_eqv}]
\label{lem:threefiltrations}
The smallest filtration is a filtration of every model; it is reflexive or symmetric if
$R$ is, and serial within the universe if $R$ is. Lemmon's filtration is a filtration of
every model with a transitive relation; it is transitive, it is reflexive if $R$ is, and it
is serial within the universe if $R$ is.
The equivalence filtration is a filtration of every model over an equivalence frame, and
it is an equivalence relation (\texttt{smallest\_reflexive}, \texttt{smallest\_symmetric},
\texttt{smallest\_serial}, \texttt{lemmon\_transitive}, \texttt{lemmon\_reflexive},
\texttt{lemmon\_serial}, \texttt{eqv\_equivalence}).
\end{lemma}

In \Isa{} the filtered worlds are a predicate on a type, and a filtration says nothing
about the elements outside it. Reflexivity is therefore stated there for the filtration
extended by the identity outside the filtered worlds (\texttt{extIdP}), in analogy to the
self-loops of Remark~\ref{rem:canonical}.

\begin{definition}[Generated submodel; cf.\ {\cite[Def.~2.5]{BlackburnDeRijkeVenema2001}}]
\label{def:generated}
Let $r$ be an admitted world of a model $\langle W,R,V\rangle$. A world is \emph{reachable}
from $r$ if it is $r$ or is reached from $r$ by finitely many steps of $R$ through admitted
worlds. The \emph{submodel generated by} $r$ is the model $\langle W_r,R,V\rangle$ whose
universe $W_r$ consists of the admitted worlds that are reachable from $r$. The world $r$ is
its \emph{root}, and $(W_r,R)$ is the \emph{generated subframe}.
\end{definition}

Truth at the admitted worlds of a generated submodel is the same as in the model
(\texttt{eval\_gen}). In the proof of the finite model property, the countermodel that
completeness provides is first restricted to the submodel generated by the refuting world.

\begin{theorem}[Finite model property; \texttt{K\_iff\_finite}, \ldots,
  \texttt{KB5\_iff\_finite}]
\label{thm:fmp}
Let $Ax$ be one of the seventeen presentations of the cube and let $n$ be
the number of distinct subformulas of $\varphi$. Then $\thm{Ax}\varphi$ if and only if
$\varphi$ is true at every admitted world of every model that has at most $2^{n}$ admitted
worlds and whose frame belongs to the class of $Ax$.
\end{theorem}
\begin{proof}
Let $\varphi$ not be a theorem of $Ax$. By Corollary~\ref{cor:cube} it is false at an
admitted world of a model over a frame of the class. We filter the submodel generated by
that world through the subformulas of $\varphi$; by Lemma~\ref{lem:filtration}, $\varphi$
is false in the filtered model, which has at most $2^{n}$ worlds. It remains to choose a
filtration whose frame belongs to the class.

For \K, \KT, \KB, \KTB, \KD{} and \KDB{} this is the smallest filtration, for \Kfour,
\Sfour{} and \KDfour{} Lemmon's filtration, and for \Sfive{} and \KTBfour{} the equivalence
filtration (Lemma~\ref{lem:threefiltrations}). Each of these classes is closed under
generated subframes. The generated subframe therefore belongs to the class, and the
filtration applies to it (\texttt{FiltrableGen\_of\_Filtrable} in \Isa,
\texttt{filtrableGen\_of\_filtrable} in \Lean).

For \Kfive, \Kfourfive, \KDfive, \KDfourfive, \KBfour{} and \KBfive{} the three filtrations
do not suffice. The smallest filtration of a Euclidean frame need not be Euclidean
(not formalised; cf.~\cite[Exercise~3.67]{ddl:C80}), and the equivalence filtration is proved
to be a filtration of equivalence frames only: its condition (2) needs reflexivity, whereas
\KBfour{} has frames that are not reflexive. Chellas~\cite[Thm.~3.20(3) and~(4)]{ddl:C80}
defines further filtrations for symmetric transitive and for transitive Euclidean models.
The proof here keeps the smallest filtration and uses that the model is generated by its
root. In a
Euclidean frame, any two worlds that are reachable from the root in at least one step are
related to each other; in a symmetric transitive frame the root is related to them as
well if it has a successor. Hence the smallest filtration of a generated submodel is
\begin{itemize}
\item Euclidean if the frame is Euclidean;
\item transitive if the frame is transitive and Euclidean, and also if it is symmetric
  and transitive;
\item symmetric if the frame is symmetric
\end{itemize}
(\texttt{smallest\_\allowbreak euclidean\_\allowbreak gen},
\texttt{smallest\_\allowbreak transitive\_\allowbreak gen\_\allowbreak euclid},
\texttt{smallest\_\allowbreak transitive\_\allowbreak gen\_\allowbreak symtrans},
\texttt{smallest\_\allowbreak symmetric}), and serial
within the universe if the frame is (Lemma~\ref{lem:threefiltrations}). The generic step is
\texttt{fmp\_of\_filtration\_gen}.
\end{proof}

The direction from non-derivability to a finite countermodel is stated separately
(\texttt{K\_fmp} to \texttt{KB5\_fmp}). Since the frames of the finite models belong to the
class of $Ax$, the theorem establishes what~\cite[Sect.~3.4]{BlackburnDeRijkeVenema2001} call
the finite frame property. In \Lean{} the finite models of Theorems~\ref{thm:gl}
and~\ref{thm:fmp} are models over a finite type of at
most $2^{n}$ worlds with the full universe (Sect.~\ref{sec:parallel}).

\subsection{Uniform substitution}
\label{sec:beyond}

\begin{definition}[Substitution]
\label{def:subst}
A \emph{substitution} $\sigma$ maps atoms to formulas; $\varphi[\sigma]$ is the result of
replacing every atom $a$ in $\varphi$ by $\sigma(a)$, and $\Gamma[\sigma]$ is the set of
the formulas $\gamma[\sigma]$ with $\gamma\in\Gamma$. A presentation is \emph{closed under
substitution} if it contains $\varphi[\sigma]$ whenever it contains $\varphi$, for every
substitution $\sigma$.
\end{definition}

\begin{lemma}[\texttt{evalP\_subst}\,/\,\texttt{eval\_subst}]
\label{lem:subst}
$\langle W,R,V\rangle,w\models\varphi[\sigma]$ if and only if
$\langle W,R,V_\sigma\rangle,w\models\varphi$, where $V_\sigma$ makes an atom $a$ true at
the worlds at which $\sigma(a)$ is true in $\langle W,R,V\rangle$.
\end{lemma}

\begin{theorem}[\texttt{DerivP\_subst}\,/\,\texttt{Deriv.subst}]
\label{thm:subst}
If $Ax$ is closed under substitution, then $\der{\Gamma}{Ax}\varphi$ implies
$\der{\Gamma[\sigma]}{Ax}\varphi[\sigma]$.
\end{theorem}

Lemma~\ref{lem:subst} is proved by induction on $\varphi$ and implies that validity on a
class of frames is preserved by substitution. Theorem~\ref{thm:subst} is proved by
induction on derivations. The schemata of Tables~\ref{tab:schemata}
and~\ref{tab:extschemata} and L\"ob's schema are closed under substitution, and so are
their unions; the theorem therefore applies to every unimodal presentation of this paper.
For $\Gamma=\emptyset$ it shows that the theorems of each of these presentations are closed
under uniform substitution, so that the unimodal logics of this paper are normal modal
logics~\cite[Def.~1.42]{BlackburnDeRijkeVenema2001}.

\subsection{Bisimulation}
\label{sec:bisim}

\begin{definition}[Bisimulation; cf.\ {\cite[Def.~2.16]{BlackburnDeRijkeVenema2001}};
  \texttt{Bisim}]
\label{def:bisim}
A \emph{bisimulation} between models $\langle W_1,R_1,V_1\rangle$ and
$\langle W_2,R_2,V_2\rangle$ is a relation $Z$ between their worlds such that, whenever
$Z\,w\,v$:
\begin{enumerate}
\item $w$ and $v$ satisfy the same atoms;
\item for every admitted $w'$ with $R_1\,w\,w'$ there is an admitted $v'$ with
  $R_2\,v\,v'$ and $Z\,w'\,v'$;
\item for every admitted $v'$ with $R_2\,v\,v'$ there is an admitted $w'$ with
  $R_1\,w\,w'$ and $Z\,w'\,v'$.
\end{enumerate}
\end{definition}

The definition is that of~\cite{BlackburnDeRijkeVenema2001} with the successors restricted
to the admitted worlds and without the requirement that $Z$ be non-empty; for models with
full universes the clauses are the usual ones.

\begin{theorem}[Invariance {\cite[Thm.~2.20]{BlackburnDeRijkeVenema2001}};
  \texttt{bisim\_invariance}\,/\,\texttt{Bisimulation.invariance}]
\label{thm:bisim}
If $Z$ is a bisimulation and $Z\,w\,v$, then $w$ and $v$ satisfy the same formulas.
\end{theorem}

By Theorem~\ref{thm:faithful}, worlds related by a bisimulation also agree on
$\maxt{\varphi}$ and, for models with full universes, on $\mint{\varphi}_{R,V}$, for every
formula $\varphi$ of the deep embedding
(\texttt{bisim\_\allowbreak invariance\_\allowbreak max}\,/\,\texttt{invariance\_\allowbreak max},
\texttt{bisim\_\allowbreak invariance\_\allowbreak min}\,/\,\texttt{invariance\_\allowbreak min}).

\begin{remark}[Invariance and the shallow embeddings]
\label{rem:shallowinv}
The shallow embeddings cannot express Theorem~\ref{thm:bisim} as a statement about all
their formulas. A quantifier over the formulas of the minimal shallow embedding ranges
over all predicates on worlds, and the resulting statement is false: for a world $w$ the
predicate $\lambda x.\ x=w$ separates $w$ from every other world, whether bisimilar to $w$
or not. The same holds for the maximal shallow embedding with
$\lambda W\,R\,V\,x.\ x=w$ (\texttt{shallow\_not\_bisim\_invariant}). Invariance holds
for the translations of the formulas of the deep embedding
(\texttt{bisim\_invariance\_max}, \texttt{bisim\_invariance\_min}); the deep embedding is
one way to define this set of predicates.
\end{remark}

\begin{definition}[Modal equivalence, image-finiteness; \texttt{ImageFinite}]
\label{def:imagefinite}
Two worlds, of one model or of two, are \emph{modally equivalent} if they satisfy the same
formulas. A model is \emph{image-finite} if every world has finitely many admitted
successors.
\end{definition}

In both formalisations image-finiteness is expressed by the existence of a list of the
admitted successors.

\begin{theorem}[Hennessy--Milner {\cite[Thm.~2.2]{HennessyMilner85}},
  {\cite[Thm.~2.24]{BlackburnDeRijkeVenema2001}}; \texttt{hennessy\_milner}]
\label{thm:hm}
Let the type of atoms be non-empty. Between two image-finite models, modal equivalence is
a bisimulation. Hence two worlds of image-finite models are modally equivalent if and only
if a bisimulation relates them (\texttt{modEquiv\_iff\_bisim}).
\end{theorem}
\begin{proof}
For condition~(2) of Definition~\ref{def:bisim}, suppose that no admitted successor of $v$
is modally equivalent to the successor $w'$ of $w$. For each of the finitely many admitted
successors of $v$ there is a formula that is true at $w'$ and false at that successor. Let
$\chi$ be the conjunction of these formulas. Then $\Diamond\chi$ is true at $w$ and false
at $v$. The empty conjunction is $\top_a$ for an atom $a$.
\end{proof}

The assumption on the atoms cannot be dropped: over an empty type of atoms there are no
formulas, so that all worlds are modally equivalent, while a world with a successor and a
world without one are not bisimilar (\texttt{hennessy\_milner\_needs\_atoms}, in \Lean{}
only). In \Isa{} every type is non-empty and the assumption does not appear.

\subsection{Compactness}
\label{sec:compactness}

\begin{definition}[Satisfiability]
\label{def:satisfiable}
A set $\Gamma$ of formulas is \emph{satisfiable} on a class of frames if some admitted
world of some model over a frame of the class satisfies all members of $\Gamma$; it is
\emph{finitely satisfiable} on the class if every finite subset of it is satisfiable on the
class.
\end{definition}

\begin{theorem}[Compactness; \texttt{compactness}]
\label{thm:compactness}
Let $Ax$ be sound for a class of frames $\Fc$, and let the canonical frame of $Ax$ be a
frame in $\Fc$. Then every set of formulas that is finitely satisfiable on $\Fc$ is
satisfiable on $\Fc$.
\end{theorem}
\begin{proof}
A finitely satisfiable set is consistent in the calculus of $Ax$ by
Theorem~\ref{thm:soundness}, since an inconsistency involves finitely many members. A
consistent set is satisfied in the canonical model by Theorems~\ref{thm:consistentacc}
and~\ref{thm:modelexistence}.
\end{proof}

The converse is immediate. The two notions therefore coincide; the formal statement is
\texttt{satisfiable\_\allowbreak iff\_\allowbreak finitelySatisfiable}. The theorem is
instantiated for \K, \KT, \KD, \Sfour{} and \Sfive.

The two formalisations state the theorem differently. In \Lean{} the type of worlds is
existentially quantified in the definition of satisfiability. In \Isa{} a type cannot be
quantified in a hypothesis. The theorem therefore has two class parameters, one at the type
of the given models and one at the canonical type, and the instances take both to be the
same class at the canonical type (Sect.~\ref{sec:parallel}).

\section{Extensions of the language}
\label{sec:dynamic}

This section extends the language in two directions (RQ3): by one box for each of several
agents (Sect.~\ref{sec:multi}), and by public announcements (Sect.~\ref{sec:pal}). The
operators of the second extension change the model. This bears on RQ4: what does a minimal
shallow embedding need for such a language?

\subsection{Multimodal logic}
\label{sec:multi}

Multimodal languages are used, for instance, for epistemic logic with several agents.

\begin{definition}[Multimodal language]
\label{def:multi}
Let $I$ be a type of \emph{agents}. The \emph{multimodal formulas} over $\At$ and $I$ are
those of Definition~\ref{def:fm} with a box $\Box_i$ for every agent $i\in I$ in place of
$\Box$. A \emph{multimodal model} has a universe, a valuation and an accessibility relation
$R_i$ for every agent. Truth is defined as in Definition~\ref{def:truth}, with the clause
that $\Box_i\varphi$ is true at $w$ if and only if $\varphi$ is true at all admitted $v$
with $R_i\,w\,v$.
\end{definition}

The type $I$ is a parameter of the development. It is not assumed to be finite, countable
or to have decidable equality.

The development of Sects.~\ref{sec:preliminaries} to~\ref{sec:shallow} is repeated for this
language: the deep and the two shallow embeddings with their faithfulness theorems; the
Hilbert calculus, with the axiom K and necessitation for every agent; abstract consistency
classes, with condition (\texttt{box}) for every agent; the canonical model, with one
relation for every agent; and soundness, completeness and the transfer to the shallow
embeddings. The proofs are those of the unimodal development with the index of the agent
added. The proof of Zorn's lemma is generic in its carrier and is reused. The calculus is
instantiated to the logics $\K_n$, $\KT_n$, $\Sfour_n$, $\Sfive_n$ and $\KDfourfive_n$, in
which every agent has the schemata of the respective unimodal logic; the index $n$ is
notation and does not denote a number of agents.

\begin{proposition}[Interaction; \texttt{canonR\_incl}, \texttt{KIncl\_iff}]
\label{prop:incl}
Let $i$ and $j$ be agents. If a presentation contains all instances of
$\Box_i\varphi\supset\Box_j\varphi$, then the
canonical relation of $j$ is included in that of $i$. The presentation that consists of
these instances is sound and complete for the models with $R_j\subseteq R_i$.
\end{proposition}

\begin{theorem}[Conservativity; \texttt{deriv\_embed\_iff}, \texttt{deriv\_embed\_iff\_S5}]
\label{thm:conservative}
Let the type of agents have one element $i$, and let the \emph{multimodal counterpart} of a
unimodal formula be obtained by replacing $\Box$ with $\Box_i$. A unimodal formula is a
theorem of \K{} if and only if its multimodal counterpart is a theorem of $\K_n$, and
likewise for \Sfive{} and $\Sfive_n$.
\end{theorem}

\subsection{Public announcements}
\label{sec:pal}

Public announcement logic serves as an example of a language whose operators change the
model; Remark~\ref{rem:noann} returns to the general case.

\begin{definition}[Announcements; cf.\ {\cite{plaza1989,plazapal}}]
\label{def:pal}
The language of \emph{public announcement logic} extends the formulas of
Definition~\ref{def:fm} by $[\psi]\varphi$, read ``after the announcement of $\psi$,
$\varphi$ holds''. Truth is extended by
\[ \langle W,R,V\rangle,w\models[\psi]\varphi \iff
   \bigl(\langle W,R,V\rangle,w\models\psi \text{ implies }
   \langle W_{\psi},R,V\rangle,w\models\varphi\bigr), \]
where $W_{\psi}$ is the set of the worlds in $W$ at which $\psi$ is true in
$\langle W,R,V\rangle$. A formula is \emph{static} if it contains no announcement.
\end{definition}

An announcement restricts the model to the worlds at which the announced formula is true.
In the semantics of Definition~\ref{def:truth} this restriction is a change of the
universe. No new model is constructed, and the universe is the only component of the
model that the recursion changes. This use of the universe goes beyond the reason for which it
was introduced (Remark~\ref{rem:universe}); Benzm\"uller and Reiche~\cite{J58} treat the domain of
evaluation as an additional argument of a shallow embedding in the same way.

The operator is defined in the same way on the maximal shallow embedding, whose formulas
take the universe as an argument: the translation is extended by
$\maxt{[\psi]\varphi}\,W\,R\,V\,w$ if and only if $\maxt{\psi}\,W\,R\,V\,w$ implies
$\maxt{\varphi}\,W'\,R\,V\,w$, where $W'$ is the set of the worlds $x$ in $W$ with
$\maxt{\psi}\,W\,R\,V\,x$.

\begin{proposition}[Faithfulness with announcements; \texttt{eval\_iff\_toMax}]
\label{prop:annmax}
For every formula $\varphi$ of public announcement logic, all $W$, $R$ and $V$, and every
world $w$: $\langle W,R,V\rangle,w\models\varphi$ if and only if
$\maxt{\varphi}\,W\,R\,V\,w$.
\end{proposition}
\begin{proof}
By induction on $\varphi$, for all universes at once. For $[\psi]\varphi$ the induction
hypothesis for $\psi$ shows that the two restricted universes coincide, and the one for
$\varphi$ applies to the restricted universe.
\end{proof}

\begin{definition}[Compositional interpretation]
\label{def:compositional}
An interpretation of the announcement operator in a shallow embedding is
\emph{compositional} if there is a function $F$ such that the translation of
$[\psi]\varphi$ is $F$ applied to the translations of $\psi$ and $\varphi$, for all formulas
$\psi$ and $\varphi$.
\end{definition}

The interpretation of Proposition~\ref{prop:annmax} is compositional: the translation of
$[\psi]\varphi$ given above is defined from $\maxt{\psi}$ and $\maxt{\varphi}$ alone. On
predicates on worlds, the formulas of the minimal shallow embedding, no such function
exists, even if $\psi$ and $\varphi$ are restricted to static formulas.

\begin{theorem}[No compositional announcement operator;
  \texttt{no\_\allowbreak minimal\_\allowbreak announcement\_\allowbreak operator}]
\label{thm:noann}
There are a type of worlds, a relation $R$ and a valuation $V$ of a type of atoms with one
element such that no function $F$
on pairs of predicates on worlds satisfies
\[ \bigl(\lambda w.\ \langle\Wd,R,V\rangle,w\models[\psi]\varphi\bigr)
   = F\,\mint{\psi}_{R,V}\,\mint{\varphi}_{R,V} \]
for all static formulas $\psi$ and $\varphi$.
\end{theorem}
\begin{proof}
Take two worlds $w_1$ and $w_2$ with the single edge $w_1\to w_2$ and an atom $p$ that is
true at $w_1$ only. Then $\mint{\Box p}_{R,V}$ and $\mint{\neg p}_{R,V}$ are the same
predicate, true at $w_2$ only. However, $[p]\Box p$ is true at $w_1$, because the
announcement of $p$ removes $w_2$ from the universe, and $[p]\neg p$ is false at $w_1$.
\end{proof}

\begin{remark}[What is minimal]
\label{rem:noann}
Theorem~\ref{thm:noann} excludes a compositional interpretation of the announcement
operator on predicates on worlds. A translation into the minimal shallow embedding that is
not compositional still exists: every formula with announcements is equivalent to a static
formula, its reduction (\texttt{eval\_reduce}; provably so by Lemma~\ref{lem:reduce}), and
the minimal translation of that formula serves.

What is minimal therefore depends on the language and on compositionality. For PML the
formulas of the minimal shallow embedding are predicates on worlds. A compositional shallow
embedding of public announcement logic needs formulas that depend on more than a world.
Formulas that take the universe as an argument, with $R$ and $V$ fixed, suffice: the
translation of Proposition~\ref{prop:annmax} passes $R$ and $V$ unchanged to the
subformulas (this specialisation is not stated as a separate theorem). So do formulas that take the relation as an argument, with
$V$ fixed: an announcement can equally be read as removing the edges into the worlds at
which the announced formula is false, and this interpretation is compositional and faithful
(\texttt{toRelAP}\,/\,\texttt{toRel}, \texttt{eval\_iff\_toRel},
\texttt{eval\_full\_iff\_toRel}).

We expect the argument to carry over to other operators that change a component of the
model which the minimal shallow embedding keeps fixed, such as the action models of dynamic
epistemic logic~\cite{10.5555/645876.671885}, which change the worlds and the relations,
and factual change~\cite{benthem2006}, which changes the valuation. These cases are not
formalised here.
\end{remark}

\begin{definition}[Calculus for announcements; cf.\ {\cite{plaza1989,plazapal}}]
\label{def:palcalc}
Let $Ax$ be a set of static formulas. The calculus of $Ax$ for the language with
announcements has the axioms and rules of Definition~\ref{def:deriv}, without hypotheses,
the \emph{reduction axioms} of Plaza~\cite{plaza1989,plazapal},
\begin{align*}
[\psi]a &\leftrightarrow (\psi\supset a), &
[\psi]\neg\varphi &\leftrightarrow (\psi\supset\neg[\psi]\varphi),\\
[\psi](\varphi\supset\chi) &\leftrightarrow ([\psi]\varphi\supset[\psi]\chi), &
[\psi]\Box\varphi &\leftrightarrow (\psi\supset\Box[\psi]\varphi),
\end{align*}
where $\alpha\leftrightarrow\beta$ stands for the two axioms $\alpha\supset\beta$ and
$\beta\supset\alpha$, and two rules: from $\varphi\supset\varphi'$ infer
$[\psi]\varphi\supset[\psi]\varphi'$ (\texttt{ann\_mono}), and from $\psi\supset\psi'$ and
$\psi'\supset\psi$ infer $[\psi]\varphi\supset[\psi']\varphi$ (\texttt{ann\_congr}).
\end{definition}

\begin{lemma}[Reduction; \texttt{deriv\_reduce}]
\label{lem:reduce}
There is a function $\mathrm{reduce}$ from formulas with announcements to static formulas
such that $\varphi\supset\mathrm{reduce}(\varphi)$ and
$\mathrm{reduce}(\varphi)\supset\varphi$ are derivable in the calculus of $Ax$ for
announcements, for every set $Ax$ of static formulas and every formula $\varphi$.
\end{lemma}

The function is defined by structural recursion. It first removes the announcements from
the subformulas of $[\psi]\varphi$ and then applies an auxiliary function that pushes an
announcement of a static formula through a static formula. No complexity measure on
formulas is needed, unlike in the elimination that rewrites with the reduction axioms from
the outside. The \Isa{} formalisation of public announcement logic by
Boserup~\cite{Public_Announcement_Logic-AFP} defines its reduction in the same way.

\begin{theorem}[Completeness with announcements; \texttt{PAL.K\_iff}, \ldots,
  \texttt{PAL.S5\_iff}]
\label{thm:pal}
Let $Ax$ be one of \K, \KT, \Sfour{} and \Sfive, and $\Fc$ its class of relations. A
formula with announcements is derivable in the calculus of $Ax$ for announcements
(Definition~\ref{def:palcalc}) if and only if it is true, in the sense of
Definition~\ref{def:pal}, at every admitted world of every model whose relation is in
$\Fc$.
\end{theorem}
\begin{proof}
Soundness is proved by induction on derivations. Completeness follows from
Lemma~\ref{lem:reduce} and Corollary~\ref{cor:cube}.
\end{proof}

The names in the heading are those of \Lean, with the namespace \texttt{PAL}; the \Isa{}
names are \texttt{K\_iffAP} to \texttt{S5\_iffAP}.

Announcement necessitation, the rule that infers $[\psi]\varphi$ from $\varphi$, is part of
the usual axiomatisations of public announcement
logic~\cite{sep-dynamic-epistemic,Public_Announcement_Logic-AFP}; it is not among the rules
of Definition~\ref{def:palcalc}. It is derivable from them (\texttt{ann\_nec}): from
$\varphi$ one obtains $(\varphi\supset\varphi)\supset\varphi$, hence
$[\psi](\varphi\supset\varphi)\supset[\psi]\varphi$ by \texttt{ann\_mono}, and
$[\psi](\varphi\supset\varphi)$ is derivable by the reduction axiom for implication. This is
the \Isa{} proof; the \Lean{} proof of \texttt{ann\_nec} goes through
Theorem~\ref{thm:pal}. The composition schema
$[\psi][\chi]\varphi\leftrightarrow[\psi\wedge[\psi]\chi]\varphi$, which is derivable in the
usual axiomatisation as well~\cite{sep-dynamic-epistemic}, is derived from
Theorem~\ref{thm:pal} (\texttt{ann\_comp}$_1$, \texttt{ann\_comp}$_2$); the semantic
fact is that announcing $\psi$ and then $\chi$ restricts the universe
to the same worlds as announcing $\psi\wedge[\psi]\chi$ (\texttt{eval\_ann\_comp}).

\begin{remark}[Seriality]
\label{rem:palD}
Theorem~\ref{thm:pal} is stated for classes of relations. A universal condition on the
relation is preserved when an announcement restricts the universe. A condition with an
existential quantifier over admitted worlds, such as seriality within the universe, is
not: the witness may be removed by the announcement. Accordingly the calculus is not sound for \KD:
the formula $[q](\Box p\supset\Diamond p)$ is derivable in the calculus of \KD{}, by the
derivation of announcement necessitation given above (not formalised for \KD), and it is
false at a world of a model with the full universe and a serial relation
(\texttt{D\_not\_preserved\_by\_announcement}, \texttt{arrowLoop\_serial}). This is not
specific to the present semantics: the restriction of a serial model to the worlds that
satisfy a formula need not be serial, and public announcement logic is studied over
logics whose models are closed under such restrictions, such as \K, \KT, \Sfour{} and
\Sfive{}~\cite{sep-dynamic-epistemic}.
\end{remark}

\begin{example}[Moore sentence]
\label{ex:moore}
Let $\mu:=p\wedge\neg\Box p$, read ``$p$, but this is not known''. Announcing $\mu$ makes it
false: afterwards $p$ is known. Accordingly $[\mu]\neg\mu$ is derivable over \Sfive{}
(\texttt{moore\_unsuccessful}), and $[\mu]\mu$ is not (\texttt{ann\_self\_not\_valid}).
\end{example}

\section{The two formalisations}
\label{sec:parallel}

Comparisons of proof assistants usually present one theorem and its proofs in several
systems~\cite{Wiedijk06}. Here one body of results is developed in two systems, and one
formalisation was written to correspond to the other: the first Hilbert calculi and their
completeness were written in both systems at once, and the further metatheory was developed
in \Lean{} first and then mirrored in \Isa. The comparison is therefore not a
controlled experiment, and the two formalisations are not independent replications: they
share definitions and the structure of the proofs.

\subsection{Correspondence}

The two formalisations correspond theory by module or group of modules, with the same
definitions and, up to a suffix in \Isa{} (\texttt{P}, \texttt{N} or
\texttt{AP}; Sect.~\ref{sec:hosts}), the same names for the main theorems. Table~\ref{tab:parallel} groups the theories and modules by
topic into \emph{layers}. Nine layers exist on both sides. The largest of them, \emph{Tests}, contains the
test theories of this paper: countermodels, the separation of the logics, and checks of
the main theorems on examples. Three rows hold material that exists on one side only: the
notation, the simp set and the tactics of the \Lean{} formalisation; the bridge of
Sect.~\ref{sec:poly} in \Isa; and in \Lean{} the port of the test theories of the entry,
which the \Isa{} session obtains by importing the entry. The correspondence of the individual declarations, and the declarations of each side that have no counterpart, are generated from the sources into the file \path{NAMES.md}.

The two formalisations also agree in their dependencies. The \emph{import graph} of a development has its theories or modules as nodes and an edge for every import; a \emph{root} is a node that imports no other node of the development. Both formalisations are organised in the layers of Table~\ref{tab:parallel}, and their import graphs agree in the order of these layers; the differences are listed below. They agree also in what they import from outside: the \Isa{} session imports the library once, in the theory of the semantics, which imports \texttt{Main} and nothing else, and the \Lean{} project imports, besides Lean's prelude, only the elaborator of \texttt{grind} from the core, in the module of its tactics; its two roots are the semantics and Zorn's lemma.

The import graphs of the two formalisations differ in four ways. \Lean{} divides what \Isa{} keeps in one theory: two modules for the two shallow embeddings against one theory, four for the multimodal language against two, two for announcements against one, and eight test modules for the calculi and the countermodels against two test theories. \Lean{} carries the notation, the simp set and the tactics as modules of their own, for which \Isa{} needs no theory, since it declares notation beside the definitions and its automation is part of the system. And Zorn's lemma, which is generic in its carrier, is a root in \Lean{} but imports the theory of the calculi in \Isa, because the list membership that its lemma on chains needs is a definition of this development there (\texttt{MemL}) and a notion of the core in \Lean; for the same reason the \Isa{} theories of the subformulas and of bisimulation import the theory of the calculi, which their \Lean{} modules do not. Finally, some theories enter the chain of imports at different points: the theory of substitution imports that of soundness in \Isa{} and the module of the schemata G and Alt1 in \Lean, and the \Isa{} theory with the schemata .3, Dense and Tr imports that of bisimulation, which its \Lean{} module does not. The bridge of Sect.~\ref{sec:poly} stands outside these layers: it is the one theory that imports a theory of the entry, and no theory imports the bridge, so no other theory of the development depends on the entry.

\begin{table}[t]
\centering
\caption{The two formalisations by layer of the import graph, generated from the sources by
\texttt{paper/table3.sh}, which also writes the theory-by-theory table that the repository
keeps. Code lines are source lines without blank lines and without the prose of comment
blocks and text blocks. Declarations are the named lemmas and theorems and the definitions,
including datatypes, structures, classes, locales, instances and interpretations; unnamed
\Isa{} lemmas and \Lean{} examples are not counted. The first nine layers exist on both sides, the
next three rows on one side only. The totals are the sums over the nine layers. Symbols
are the non-blank characters of the code lines.}
\label{tab:parallel}
\small
\begin{tabular}{@{}lrrrr@{}}
\toprule
& \multicolumn{2}{c}{Code lines} & \multicolumn{2}{c}{Declarations} \\
\cmidrule(lr){2-3}\cmidrule(lr){4-5}
Layer & Isa & Lean & Isa & Lean \\
\midrule
Embeddings and translations & 197 & 208 & 69 & 53 \\
Calculi and soundness & 324 & 500 & 127 & 120 \\
Model existence & 380 & 474 & 75 & 79 \\
Completeness and transfer & 517 & 690 & 103 & 112 \\
The twenty logics & 1351 & 1475 & 287 & 259 \\
Beyond canonicity & 1496 & 1393 & 235 & 200 \\
Agents and announcements & 1233 & 1294 & 243 & 240 \\
Metatheory of the deep embedding & 256 & 347 & 67 & 76 \\
Tests & 2249 & 3159 & 667 & 627 \\
\midrule
Notation, simp set and tactics & --- & 181 & --- & 9 \\
The bridge to the entry & 64 & --- & 22 & --- \\
Ports of the released AFP tests & --- & 1853 & --- & 225 \\
\midrule
Total of the nine layers on both sides & 8003 & 9540 & 1873 & 1766 \\
Symbols of these layers, each named Isabelle symbol as one & 341239 & 348377 & & \\
\bottomrule
\end{tabular}

\end{table}

\subsection{Differences due to the logics}
\label{sec:logicdiff}

Three differences between the statements of the two formalisations are due to the logics of
the two systems: HOL has no quantification over types inside a statement, no empty types
and no dependent types. This subsection treats the first two. The third determines how
sets of worlds are represented, which in \Lean{} is a choice; it is treated with the
choices of encoding (Sect.~\ref{sec:encoding}).

\paragraph*{Quantification over types.} In HOL a statement can quantify over types only
universally and only at the outermost level. This matters for completeness, which needs a
type of worlds on which the canonical model can be built (Remark~\ref{rem:worldtype}). In
\Lean, Corollary~\ref{cor:cube} is a single equivalence: a formula is derivable if and only
if it is valid over all types of worlds of one universe level. In \Isa{} the soundness
direction can be stated for all types, with the type of worlds as a type variable. The
completeness direction cannot: its hypothesis, validity over all types of worlds, would
quantify over types inside the statement. At a fixed but arbitrary type of worlds the
equivalence would be false, since completeness fails on a type with one element
(Sect.~\ref{sec:poly}). Soundness is therefore proved for every type of worlds, and the
equivalence is stated at the canonical type. The same applies to strong completeness and to
compactness (Theorem~\ref{thm:compactness}). For weak completeness the restriction to the
canonical type is not necessary. For each of the seventeen presentations of the cube, the equivalence holds on every type of worlds into which the
natural numbers inject: a finite countermodel (Theorem~\ref{thm:fmp}) is copied into such a
type along an injection, with a self-loop at every world outside the image
(\texttt{iff\_of\_injection}; \texttt{K\_iff\_of\_injection} to
\texttt{KB5\_iff\_of\_injection}). In \Isa{} the hypothesis on the type can be a type
class, so that the type of worlds is a type variable with a sort constraint
(\texttt{K\_iff\_infinite}). Together with soundness at every type of worlds, each of these
theorems, taken at the type of the natural numbers, yields the equivalence that \Lean{}
states for the types of worlds of the lowest universe level, since validity over all these
types implies validity over that type. The mechanism of~\cite{KuncarPopescu19}, which transfers
statements about types to statements about sets, does not remove the difference: it
extends the logic by two rules, but provides no quantifier over types inside a
statement.

\paragraph*{Non-empty types.} Every type of HOL is non-empty, and a type of \Lean{} may be
empty. The \Lean{} statements carry the assumption that the type of atoms is non-empty
where a proof needs an atom: in the Hennessy--Milner theorem (Theorem~\ref{thm:hm}), where
the assumption is necessary, and in five theorems that characterise a frame condition by
the validity of its schema (\texttt{D\_correspondence} and its analogues for G, Alt1,
Dense and Tr). Some test theorems of \Lean{} take an atom as an explicit argument
instead, for example the frame characterisation of L\"ob's schema and the reverse
correspondences for T, B and 4, and some assume that the type of worlds is non-empty.
\Isa{} needs none of these, since its types are non-empty.

\subsection{Choices of encoding}
\label{sec:encoding}

\paragraph*{Sets of worlds.} The semantics has a universe so that the set of worlds of a
model can be a proper subset of a type. A model whose worlds are defined by a property,
namely the canonical model, the trace model of \GL{} and a filtered model, can be
represented in two ways: on the subtype of the elements with the property, with the full
universe, or on the whole type, with the property as the universe. The \Lean{} formalisation
uses subtypes, and the \Isa{} formalisation uses the universe. In \Lean{} this is a choice.
In HOL a type cannot depend on terms, and the canonical and the filtered models depend on
the presentation and on the given model; the generic development
therefore uses the universe; local type definitions~\cite{KuncarPopescu19} could replace
it only in part. The difference has three consequences:
\begin{itemize}
\item the self-loops of the canonical relation in \Isa{} (Remark~\ref{rem:canonical});
\item statements about the trace model of \GL{} hold for all elements of the type in
  \Isa{} and for the traces in \Lean;
\item a finite countermodel (Theorems~\ref{thm:gl} and~\ref{thm:fmp}) is a finite type in
  \Lean{} and a finite universe within a type in \Isa; its existential frame conditions
  are accordingly unrelativised in \Lean{} and relativised in \Isa.
\end{itemize}

\paragraph*{Sets of formulas.} In both formalisations a set of formulas is a predicate and a
finite set of formulas is a list, and numbers are used only where a result counts
(Theorems~\ref{thm:order}, \ref{thm:gl} and~\ref{thm:fmp}) and for the injections of
Sect.~\ref{sec:logicdiff}. The \Isa{} formalisation thus does not use the
type of sets of the \Isa{} library and its automation for its sets of formulas and of
worlds. This keeps the two formalisations aligned. Library sets occur in three places only:
in the proofs about the injections of Sect.~\ref{sec:logicdiff}, in the hypothesis of
\texttt{evalP\_restrict} (Remark~\ref{rem:universe}), and in two enumerations of the test
theories.

\paragraph*{Zorn's lemma.} The lemma \texttt{subset\_Zorn} of the \Isa{} library is stated
for sets and not for predicates, and \Lean{} without Mathlib has no version of Zorn's
lemma. Both formalisations prove it (Sect.~\ref{sec:acc}); chains and the Bourbaki--Witt
argument are \ZornLines{} lines of code in \Isa.

\paragraph*{The type of atoms.} The type of atoms is a parameter because the calculus for
announcements obtains propositional theorems that it needs from the unimodal
calculus by taking formulas with announcements as atoms (\texttt{ofValid}). Since the entry
fixes the type of atoms, the polymorphic embeddings are related to it by the bridge of
Sect.~\ref{sec:poly}: \BridgeLines{} lines of code, which derive the four faithfulness
theorems of the entry from their polymorphic versions. No theory imports the bridge.

\paragraph*{Logics as structures.} One argument serves all logics (RQ1) in the following
way. Soundness, completeness, strong completeness, the two transfer theorems and the comparison
of logics by their classes of frames are proved once,
for a structure that consists of a presentation, a class of frames, soundness of the
presentation for the class, and the membership in the class of the canonical frame of
every extension of the presentation. In
\Lean{} this is a structure with a type class for the last component; in \Isa{} it is a
pair of locales (\texttt{LogicP}, \texttt{CanonicalLogicP}), with an interpretation for
every logic. There are \NumInterp{} instances, one for each presentation of the twenty
logics, and each yields ten generic theorems (eleven in \Lean, where compactness is one of
them), for example \texttt{KTP.complete} in \Isa{}
and \texttt{Logic.KT.complete} in \Lean.

\subsection{Size and automation}

The \Isa{} formalisation has fewer lines of code and fewer symbols than the \Lean{} formalisation (Table~\ref{tab:parallel}). Lines and characters are both imperfect units for a
comparison between the systems. Layout affects lines: an \Isa{} statement can put each \texttt{assumes} and
\texttt{shows} on a line of its own or not, and a \Lean{} statement each hypothesis. Encoding affects characters: \Isa{} sources represent a symbol such as $\forall$ by a named token, and the table counts each such token as one symbol.

\paragraph*{Proof search in \Isa.} A user of \Isa{} may apply automation from the start.
The methods \texttt{auto}, \texttt{blast}, \texttt{metis} and \texttt{meson} close steps
without intermediate statements, and \texttt{sledgehammer} finds such proofs by calling
external provers. The \Isa{} formalisation is written in this style. What the automation
saves can be measured here, because the \Isa{} theories were first written with explicit
proofs that follow the \Lean{} proofs step by step, and the automation was applied
afterwards; material added after the measurement, such as the injections of
Sect.~\ref{sec:logicdiff}, was written with automation directly and is not part of it. The
saving is the number of code lines, counted as in
Table~\ref{tab:parallel}, that the corresponding revisions of the repository removed; the
revisions and the scripts are listed in the file \path{measurements/README.md}. It
has three parts:
\begin{itemize}
\item the methods \texttt{auto}, \texttt{blast}, \texttt{metis} and \texttt{meson} in place
  of explicit intermediate steps: $1561$ lines;
\item two runs of \texttt{sledgehammer} over the sources: the first visited all $2445$
  goals of fourteen theories, the second the $454$ structured proof steps of all theories;
  at $259$ places of the sources a one-line proof that it found replaced a
  structured proof block, and $241$ of these remain in the final sources: $1916$ lines;
\item the interpretations of the locales for the logics, discharged by
  \texttt{unfold\_locales} with named rules, and eight theorems of strong completeness,
  each obtained by one application of Theorem~\ref{thm:strong}: $212$ lines.
\end{itemize}
Together these are $3689$ code lines of proofs, about a third of what the \Isa{} code
would be with explicit proofs (\IsaCodeLines{} code lines now). With explicit proofs the
\Isa{} formalisation would thus be longer than the \Lean{} formalisation, which has
\LeanCodeLines{} code lines.
The search of \texttt{sledgehammer} drew almost only on the development itself. Of the
$1443$ premises that the proofs at these $259$ places cite, five are lemmas of \texttt{Main}
(extensionality, a rule for Hilbert's choice operator and three facts about orders, used at
the natural numbers), in three proofs of the first run. Every other premise is a
definition, lemma, locale assumption, local fact or induction hypothesis of the
development. Beyond these five, the library enters these proofs only through the
simplifier, the classical reasoner and the logic.
The first run, which did not cover the test theories, did not adopt proofs
by \texttt{smt}, proofs that leave a frame condition implicit and four proofs that need an
explicit instantiation ($76$ blocks). The second run dropped these criteria and covered all
theories. Its proofs found with \texttt{smt} are kept: the solver veriT returns a
certificate that \Isa{} reconstructs in its kernel. A further $24$ proofs found by the
second run were not adopted, because with their reconstruction the session exceeds the
time allowed for it.

In this development, search did not succeed in three kinds of situations. It did not
synthesise a predicate:
irreflexivity from converse well-foundedness needs the predicate $\lambda x.\ \neg R\,x\,x$
in an induction principle, and \texttt{blast} found the proof only when the induction rule
was supplied. It was limited by the depth of a Hilbert derivation: \texttt{metis}
reconstructed derivations of one or two axiom instances and failed on longer ones, some of
which \texttt{meson} found. Finally, it did not construct a witness: five of the eight
conditions of Theorem~\ref{thm:tabacc} needed a branch to be given, after which the
remaining goals were closed automatically. The eight longest proofs that remain written by
hand each contain an induction or a constructed witness.

\paragraph*{Proofs in \Lean.} The \Lean{} core provides \texttt{simp} and \texttt{grind},
and premise selection for \texttt{grind} (\texttt{grind +suggestions}). It provides no
hammer, that is, no tactic that hands a general goal to external provers and reconstructs
the proof they return; \texttt{bv\_decide} does this only for goals encoded as Boolean or
bit-vector problems. Premise selection was not used in the development. In a test with
\Lean{} 4.35.0, \texttt{grind +suggestions} closed the three theorems behind
Lemma~\ref{lem:local}(2) in one call each when the development's own lemmas for them were
in scope, by selecting these lemmas; with only the calculus in scope it derived none of
them. The proofs of the \Lean{} formalisation are written without premise selection and without
external provers, with the help
of three tactics of the project:
\texttt{modal\_simp} and \texttt{modal\_grind} unfold the definitions of the embeddings and
call \texttt{simp} and \texttt{grind},
and \texttt{finite\_model} evaluates formulas on finite frames. \texttt{grind} itself is
used directly once. For example, each of the three rules of Lemma~\ref{lem:local}(2) is one
call of \texttt{meson} in \Isa{} and ten to fifteen lines in \Lean. Together
with the saving measured above, this indicates that the difference in code lines is due to
the available automation more than to the proof languages.

A hammer for \Lean{} exists as a separate development~\cite{ZhuCAJW26,QianCBA25,CluneQBA24}, and Mathlib would
add a library to search; neither was evaluated here. These proofs did not need a library:
the premises
that \texttt{sledgehammer} used come almost only from the development itself, and in
\Lean{} the core library enters in the same way as the simplifier and the logic do in
\Isa.

\paragraph*{Model finding.} In \Isa{} the countermodels of Remark~\ref{rem:nitpick} can be
found automatically. For each of the $44$ statements of
non-validity behind Theorem~\ref{thm:order}, \texttt{nitpick}~\cite{nitpick} finds a
countermodel when asked to search the types of worlds with one to three elements; no other
input is given. The session
\texttt{FaithfulPMLinHOL\_Nitpick} of the artifact, which contains these $44$ searches and
the enumerations below, checks in $7$ to $12$\,s. With the option
\texttt{card} it searches on a given number of worlds, and with \texttt{max\_genuine} it
lists up to a given number of models; this is how such logics are explored, for instance
the intuitionistic modal cube~\cite{R61a}.
The enumeration is useful on the minimal shallow embedding; on the deep one it mostly
yields repetitions. For T on the frames of \KDfourfive{} there are $27$
countermodels with three worlds, in five isomorphism classes; on the minimal shallow
embedding \texttt{nitpick} lists one model of each class, and repetitions that differ only
in a Skolem function. On the deep embedding every interpretation of the recursive truth
predicate on the subformulas counts as a separate model: with two worlds, the first $50$
models that \texttt{nitpick} reports are the $2$ countermodels, each repeated. Both
searches are part of the session \texttt{FaithfulPMLinHOL\_Nitpick}.

The \Lean{} core has no counterpart of \texttt{nitpick}. It
provides \texttt{bv\_decide}, a SAT-based decision procedure that reports a falsifying
assignment when it fails; it applies only after frame, valuation and formula have been
encoded by hand as Boolean variables for a fixed number of worlds. The package
\texttt{plausible} tests statements on random instances. In the \Lean{} formalisation every
countermodel is therefore written down; those of the test suite are taken from the \Isa{}
side. Once a countermodel is given, the proof of non-derivability is the same in both
systems, soundness of the calculus and a finite check (Corollary~\ref{cor:nonderiv}). The
difference lies before the proof, in finding the countermodel, which matters where
countermodels are explored and not only verified, as in teaching~\cite{BenzmuellerFuenmayorPasetto26}.

The axioms on which the main \Lean{} theorems depend are recorded in the file
\path{Check.lean}; bisimulation invariance (Theorem~\ref{thm:bisim}), the filtration lemma
(Lemma~\ref{lem:filtration}) and the soundness of L\"ob's schema depend on no axiom.

\section{Related work}
\label{sec:related}

We discuss the closest work first: embeddings of modal logics in HOL, and libraries of
formalised modal logic. The individual methods and results follow.

\paragraph*{Deep and shallow embeddings.} The shallow embeddings of non-classical logics in HOL on
which \logikey{} builds originate in the automation of multimodal and quantified multimodal logics in simple type theory~\cite{B9,J23,J41} and are the basis of the \logikey{} methodology~\cite{J48,BenzmuellerKirchnerPasetto26}. For
the normal modal logics they yield theorem provers by translation into HOL and the use of
HOL provers, without object-level calculi~\cite{LPAR2017}. The modal cube was verified in
\Isa{} for such a shallow embedding by Benzm\"uller, Claus and
Sultana~\cite{BenzmuellerClausSultana15}: the correspondences between the axioms and their
frame conditions, alternative axiomatisations and, on the level of frame conditions, that
the inclusions are proper. Theorems~\ref{thm:strict} and~\ref{thm:order} establish the
inclusions and their strictness for the logics of deep calculi. Public announcements were
embedded shallowly by Benzm\"uller and Reiche~\cite{J58}, with the domain of evaluation as
an argument of formulas, like the universe in our maximal shallow embedding. Benzm\"uller~\cite{CADE2025,C102afp} related a deep embedding of PML to two
shallow embeddings by faithfulness theorems; the journal version adds quantified Boolean
formulas~\cite{BenzmuellerKirchner26JAIR}. The approach has since been carried over to
first-order modal logic~\cite{FOMLinHOL} and to monadic second-order logic~\cite{MSOinHOL}. These developments relate the embeddings semantically. The present paper
adds proof calculi to the deep embedding and transfers their soundness and completeness to
the shallow embeddings; to our knowledge, no other formalisation does this.

\paragraph*{Libraries.} The HOLMS library of Bilotta, Maggesi and Perini Brogi~\cite{BilottaMaggesiPeriniBrogi26}, in HOL Light, provides a Hilbert-style deducibility relation, parametric in the axiom
schemata and in a set of hypotheses, and relational
semantics for \K, \KT, \KTB, \Kfour, \Sfour, \Sfive{} and \GL. Its completeness proof, with
respect to finite frames, has a part common to all logics and a part for each logic. The
library also implements proof search in labelled sequent calculi, embedded in the goal
stack of HOL Light, which returns a proof or a countermodel. It is the
closest counterpart of Sects.~\ref{sec:completeness} and~\ref{sec:gl}, in one system. Unlike
in Definition~\ref{def:deriv}, necessitation applies there to theorems only, so that the
hypotheses are local. HOLMS has no shallow
embeddings of the modal formulas that are related to the deep one by faithfulness theorems.
It has been extended to \textbf{Grz}, through the translation into \GL, with a verified
prover that returns a proof or a countermodel~\cite{BilottaMaggesiPeriniBrogi26b}. The Foundation project of Saitou and Noguchi~\cite{Foundation,SaitouNoguchi26}, in \Lean{} with Mathlib, formalises the incompleteness
theorems and provability logic, including the arithmetical completeness of \GL{} and
\textbf{Grz}. Its library of modal logic, which contains Hilbert systems and Kripke
completeness for the logics of the cube and many others and a formalisation of filtration,
has been maintained in a separate repository since
2026.\footnote{\url{https://github.com/FormalizedFormalLogic/ModalLogic}} Our \Lean{}
formalisation does not use Mathlib and corresponds to the \Isa{}
formalisation.

\paragraph*{Languages generic in their operators.} Girlando and Montesi~\cite{GirlandoMontesi26} formalise modal logic in the \Lean{} library CSLib for a signature
of polyadic operators, of which basic modal logic, basic temporal logic and
Hennessy--Milner logic are instances. Their development is a deep embedding, built on
Mathlib: formulas are an inductive type, and satisfaction is defined by recursion on them.
Each formula also has a denotation, its set of true worlds, defined compositionally and
proved to agree with satisfaction; this corresponds to our minimal shallow translation and
its faithfulness. Lean predicates can serve as atoms. The fifteen logics of the modal cube
are defined there semantically, as the sets of formulas valid on classes of models, with
inclusions between them and with frame correspondences for the schemata T, B, 4, 5, D and
G; the strictness of the inclusions is not treated. There is no counterpart of the maximal
shallow embedding, and there are no proof calculi, hence no completeness theorems. The
development is generic in the atoms
and in the operators and treats semantics and frame correspondence. Ours is
generic in the atoms and in the axioms and has three separate languages (unimodal,
multimodal, with announcements). The two kinds of generality are independent.

\paragraph*{Abstract consistency.} The method originates with Smullyan's unifying
principle~\cite{Smullyan1963} and his analytic consistency properties~\cite{Smullyan1968}. Andrews~\cite{Andrews71} carried it to type theory, and Fitting~\cite{Fitting1983} to modal logics, with consistency properties for \K, \Kfour, \KT,
\Sfour, \KD{} and \KDfour{} and, in a non-analytic form, for further logics. \BBK{}~\cite{BKK2004} used it for higher-order logic with several forms of extensionality; their
model existence theorems assume saturation. In \Isa, Berghofer's formalisation of
Fitting's textbook on first-order logic~\cite{FOL_Fitting-AFP} derives completeness of
natural deduction from a model existence theorem. The framework of Blanchette, Popescu
and Traytel~\cite{Abstract_Completeness-AFP,BlanchettePT17} separates an abstract
completeness argument from the calculus by coinductive methods. The framework of Boserup
(formerly From) for synthetic completeness proofs~\cite{Synthetic_Completeness-AFP} is instantiated to
propositional, modal, hybrid and first-order calculi. Closest to
Sect.~\ref{sec:acc} is the work of From and Schlichtkrull~\cite{FromSchlichtkrull25}, with
the accompanying entry of Boserup and Schlichtkrull~\cite{Abstract_Consistency_Property-AFP}: abstract consistency properties as \Isa{}
locales, assembled from \emph{consistency kinds} for the individual kinds of conditions, and instantiated to
first-order logic with restricted instantiation, to second-order logic over general models
and to a hybrid logic with propositional quantification. Their framework is generic in the
connectives. It includes a kind for modal operators, which no instance uses so far; in
particular it is not instantiated to the logics of the modal cube. Ours is specific to PML and its two extensions and is parametric in the axioms.
For propositional logic, Michaelis and Nipkow~\cite{MichaelisNipkow17} prove a sequent
calculus, natural deduction, a Hilbert calculus and resolution sound and complete and
translate between them. The completeness proof for HOL of Benzm\"uller and Kirchner~\cite{HOLinHOL} follows the method of \BBK; the present development applies the method to PML, with a model
existence theorem that does not assume saturation.

\paragraph*{Formalised modal completeness.} Several formalisations prove completeness of
modal Hilbert calculi with canonical models. Closest to Sect.~\ref{sec:completeness} is
Boserup's formalisation of epistemic logic in \Isa{}~\cite{Epistemic_Logic-AFP,FromJV21},
which parameterises a multi-agent calculus by a set of axioms, constructs a canonical
model with a generic truth lemma, and instantiates it to systems between \K{} and \Sfive.
Bentzen~\cite{Bentzen2021} proves completeness of \Sfive{} in Lean~3. Maggesi and Perini
Brogi~\cite{MaggesiPeriniBrogi21,MaggesiPeriniBrogi23} prove completeness of \GL{} in HOL
Light with a finite model, since \GL{} is not compact.

\paragraph*{Model theory and multi-agent logics.} Xu and Norrish~\cite{XuNorrish20}
formalise the model theory of PML in HOL4: bisimulation, the Hennessy--Milner theorem, the
finite model property by selection and by filtration, and a version of van Benthem's
characterisation theorem. The Hennessy--Milner theorem is also proved for image-finite
labelled transition systems in CSLib by Montesi, Peressotti and Rademaker~\cite{MontesiPeressottiRademaker26}, and a Hennessy--Milner logic for nominal transition
systems is proved adequate for bisimulation in Nominal Isabelle by Weber, Eriksson,
Parrow, Borgstr\"om and Gutkovas~\cite{Modal_Logics_for_NTS-AFP}. Completeness is
formalised for coalition logic with common knowledge in \Lean{} by
Obendrauf, Baanen, Koopmann and Stebletsova~\cite{ObendraufBKS24}, with a finite model
obtained from a canonical one by filtration, and with canonical models for a multi-agent
version of \textbf{S4.2} in \Isa{} by Gamboa Guzman and Rozier~\cite{GamboaGuzmanRozier24}.
Hagemeier and Kirst~\cite{HagemeierKirst22} prove completeness of intuitionistic epistemic
logic for finite contexts constructively in Coq and show that completeness for arbitrary
contexts is equivalent to the law of excluded middle.

\paragraph*{Tableaux and announcements.} Doczkal and Smolka~\cite{DoczkalSmolka12}
prove a Hilbert axiomatisation of \K{} with transitive closure complete in Coq,
constructively, via a Gentzen system and a decision procedure. Wu and Gor\'e~\cite{WuGore19} formalise verified tableau calculi with decision procedures for \K, \KT{}
and \Sfour{} in Lean~3. Gattinger~\cite{Gattinger22}
formalises a tableau calculus for \K{} in Lean~3 with soundness, completeness and Craig
interpolation. The calculi of Sect.~\ref{sec:tableau} do not aim at a decision procedure;
they serve to apply the model existence theorem to a second kind of calculus. Public
announcement logic is formalised in Lean~3 over \Sfive{} by Li~\cite{Li20} and in \Isa{} by
Boserup~\cite{Public_Announcement_Logic-AFP}. Lescanne and Puiss\'egur~\cite{LescannePuissegur07} formalise a dynamic logic of common
knowledge in Coq, as a Hilbert system.

\section{Conclusion}
\label{sec:conclusion}

We have extended the deep embedding of PML in HOL with Hilbert calculi and cut-free
tableau calculi, proved them sound and complete, and transferred soundness and completeness
to the two shallow embeddings. The main result is this transfer: the calculi are sound and
complete proof systems for the shallow embeddings. The results are formalised in \Isa{} and
in \Lean. We return to the research questions of Sect.~\ref{sec:intro}.

\emph{RQ1.} One derivability relation and one model existence theorem for abstract
consistency classes, both parametric in the presentation, yield soundness and strong
completeness for the fifteen logics of the modal cube and for five further logics, and
they determine the order of the cube over a type of atoms with one element
(Theorem~\ref{thm:order}). What remains to be proved
for an individual logic is the soundness of its schemata and the membership of the
canonical frame in its class of frames; a logic is an instance of one generic structure
(Sect.~\ref{sec:parallel}).

\emph{RQ2.} Soundness and completeness carry over to both shallow embeddings, as
equivalences between derivability and the validity of the translated formula on the frames
of the logic, in \Isa{} at the canonical type of worlds (Theorem~\ref{thm:shallow}). Each
direction composes a theorem about the
calculus with a faithfulness theorem. A user of a shallow embedding can thus show validity
by a derivation and refute it by a countermodel, which can be chosen finite for the logics
of the cube and for \GL.

\emph{RQ3.} The model existence theorem applies unchanged to cut-free tableau calculi and
yields the admissibility of cut; further calculi can be added in the same way. For \GL{}
the canonical model is replaced by a finite model that is built from the same maximal
consistent sets. The results extend to a multimodal language and to public announcements.
The uniformity of the argument has a limit: for confluence and density the membership of the canonical
frame in the class is proved for the consistent sets of the Hilbert calculus only, not for
an arbitrary abstract consistency class (Proposition~\ref{prop:extcanon}).

\emph{RQ4.} The universe matters in three places. First, a frame condition with an
existential quantifier, such as seriality, must require the witness to be admitted; on the
full universe the unrelativised condition suffices. Second, an announcement restricts the
universe. The announcement operator therefore has a compositional interpretation in the
maximal shallow embedding (Proposition~\ref{prop:annmax}) and none on predicates on
worlds, the formulas of the minimal one (Theorem~\ref{thm:noann}). What is minimal thus
depends on the language: a compositional shallow embedding of public announcement logic
needs formulas that depend on more than a world, for instance on the universe or on the
relation (Remark~\ref{rem:noann}). We expect the argument to carry over to other operators
that change a component of the model which the minimal shallow embedding keeps fixed.
Third, invariance under bisimulation holds for the translations of the formulas of the
deep embedding, but not for all formulas of a shallow embedding
(Remark~\ref{rem:shallowinv}).

\emph{RQ5.} The two formalisations are aligned in their structure and in the names of their
theorems. Three differences between their statements are due to the logics. In HOL, a
statement quantifies over types only universally and at the outermost level, so the
completeness direction cannot quantify over all types of worlds. Strong completeness is
therefore stated at the canonical type; weak completeness of the logics of the cube also
holds on every type into which the natural numbers inject. The types of \Lean{} may be empty, which adds an assumption
to the Hennessy--Milner theorem and to five correspondence theorems, and an explicit atom
or a non-empty type of worlds to some test theorems. Some models have as worlds only the elements with a property; the
worlds of the canonical model, for instance, are the maximal consistent sets. \Lean{}
represents such a model on the subtype of these elements. HOL has no dependent types, so
this subtype, which depends on the presentation, does not exist there; \Isa{} represents
the model on the whole type, with the property as its universe. The other differences
are choices of encoding. The comparison is not a controlled experiment, and the two
formalisations are not independent replications (Sect.~\ref{sec:parallel}). Beyond the
statements, the systems differ in
automation. In \Isa, the automation saves a third of the code that explicit proofs would
need, its search drawing almost only on the development's own facts, and \texttt{nitpick}
finds and enumerates the countermodels that the \Lean{} formalisation has to be given. The
\Lean{} core has premise selection for \texttt{grind}, which in a test proved the
theorems behind Lemma~\ref{lem:local}(2) only when the lemmas of the development were in
scope, and no model finder for goals of this kind
(Sect.~\ref{sec:parallel}).

\paragraph*{Future work.} The development does not cover quantifiers. For first-order
modal logic the abstract consistency classes would need a condition for negated universal
formulas and the Lindenbaum construction a supply of fresh parameters, as in the
formalisation of HOL in HOL~\cite{HOLinHOL}; embeddings with faithfulness proofs exist for
quantified Boolean formulas~\cite{BenzmuellerKirchner26JAIR}, for first-order modal logic~\cite{FOMLinHOL} and for monadic second-order logic~\cite{MSOinHOL}. The finite model property is one step from decidability, which requires
turning the bound of Theorem~\ref{thm:fmp} into a verified procedure. The tableau calculi
could be extended to further logics of the cube, and the calculi for \Kfour{} and \Sfour{}
replaced by analytic ones. The argument of Theorem~\ref{thm:noann} could be formalised for
other operators that change the model, such as the action models of dynamic epistemic
logic and factual change. Finally, the three languages of this paper are separate
datatypes with separate calculi; a language that is generic in its operators, as in~\cite{GirlandoMontesi26}, with a calculus that is generic in its axioms, would subsume
them.

\paragraph*{AI assistance.}
Claude (Anthropic) was used in continuous dialogue with the authors over several hundred
rounds. Starting from the authors' earlier papers and their \Isa{} development, it wrote
proof scripts of both formalisations, drafted and revised the text, and reviewed both
against the sources. What to prove and how to organise
the development were the authors' decisions, and the authors are responsible for all
content. The proofs are machine-checked by Isabelle2025-2, by Isabelle2026 and by Lean~4
release 4.35.0,
independently of how they were written.

\bibliographystyle{plainurl}
\bibliography{chris,literature,extra}

\end{document}